\pdfoutput=1
\documentclass{article}

\usepackage{PRIMEarxiv}

\usepackage[utf8]{inputenc}
\usepackage[T1]{fontenc}
\usepackage{amssymb}
\usepackage{amsmath}
\usepackage{amsthm}
\usepackage{amsfonts}
\usepackage{booktabs}
\usepackage{multirow}
\usepackage{array}
\usepackage{tabularx}
\usepackage{float}
\usepackage{placeins}
\usepackage{nicefrac}
\usepackage{microtype}
\usepackage{graphicx}
\usepackage{xcolor}
\usepackage{xspace}
\xspaceaddexceptions{\%}
\usepackage{fancyhdr}
\usepackage[round]{natbib}
\usepackage{url}
\usepackage{xurl}
\usepackage{hyperref}
\hypersetup{colorlinks=true, linkcolor=blue, citecolor=blue, urlcolor=blue}
\hypersetup{pdftitle={Ask the LLM Again or Ask Someone Else? How Repeated Failures of Large Language Models Change the Value of Human Review},
  pdfauthor={Zihan Chen, Di Mu},
  pdfkeywords={human-AI complementarity, large language models, human-in-the-loop, human review, human oversight, correlated errors, repeated sampling, self-consistency, delegation}}

\newtheorem{proposition}{Proposition}
\newtheorem{corollary}{Corollary}
\theoremstyle{definition}
\newtheorem{hypothesis}{Hypothesis}

\newcommand{\cbNq}{396\xspace}
\newcommand{\cbNpeople}{643\xspace}
\newcommand{\cbNans}{4,831\xspace}
\newcommand{\cbNmedian}{12\xspace}
\newcommand{\cbNmin}{4\xspace}
\newcommand{\cbRuns}{50\xspace}
\newcommand{\nBoot}{2,000\xspace}
\newcommand{\hX}{58.7\xspace}
\newcommand{\hRho}{0.18\xspace}
\newcommand{\gX}{87.0\xspace}
\newcommand{\gRho}{0.76\xspace}
\newcommand{\gAlwaysWrong}{4.8\xspace}
\newcommand{\gAlwaysRight}{72.0\xspace}
\newcommand{\gNextOne}{20.8\xspace}
\newcommand{\gPersonOne}{51.1\xspace}
\newcommand{\gNextThree}{7.4\xspace}
\newcommand{\gPersonThree}{55.9\xspace}
\newcommand{\gNextTen}{2.2\xspace}
\newcommand{\gPersonTen}{59.7\xspace}
\newcommand{\gGapOne}{30.3\xspace}
\newcommand{\gGapOneLo}{19.8\xspace}
\newcommand{\gGapOneHi}{39.4\xspace}
\newcommand{\gNever}{19\xspace}
\newcommand{\gHumanNever}{62.2\xspace}
\newcommand{\gCorrPH}{0.13\xspace}
\newcommand{\gRhoLo}{0.70\xspace}
\newcommand{\gRhoHi}{0.81\xspace}
\newcommand{\lX}{63.9\xspace}
\newcommand{\lRho}{0.55\xspace}
\newcommand{\lNextOne}{28.5\xspace}
\newcommand{\lPersonOne}{50.6\xspace}
\newcommand{\lNextThree}{15.1\xspace}
\newcommand{\lPersonThree}{46.9\xspace}
\newcommand{\gLoRho}{0.87\xspace}
\newcommand{\hRhoLo}{0.15\xspace}
\newcommand{\hRhoHi}{0.21\xspace}
\newcommand{\gXminusH}{28.3\xspace}
\newcommand{\gNeverMoral}{14\xspace}
\newcommand{\moralHuman}{74.1\xspace}
\newcommand{\moralG}{72.1\xspace}
\newcommand{\mathGNextOne}{32.7\xspace}
\newcommand{\mathGPersonOne}{32.4\xspace}
\newcommand{\mathGNextThree}{14.2\xspace}
\newcommand{\mathGPersonThree}{31.2\xspace}
\newcommand{\mathH}{55.8\xspace}
\newcommand{\moralGNextOne}{8.0\xspace}
\newcommand{\moralGPersonOne}{71.6\xspace}
\newcommand{\moralNq}{84\xspace}
\newcommand{\asCorrAssisted}{0.44\xspace}
\newcommand{\asCorrAlone}{0.13\xspace}
\newcommand{\asAccAssisted}{78.2\xspace}
\newcommand{\asAfterOneAssisted}{54.0\xspace}
\newcommand{\asAfterOneAlone}{51.1\xspace}
\newcommand{\asAfterThreeAssisted}{52.8\xspace}
\newcommand{\asAfterThreeAlone}{55.9\xspace}
\newcommand{\asSlope}{0.23\xspace}
\newcommand{\asSlopeTen}{2.3\xspace}
\newcommand{\asSlopeSE}{0.03\xspace}
\newcommand{\asLevel}{\ensuremath{-}0.01\xspace}
\newcommand{\asLevelSE}{0.03\xspace}
\newcommand{\simNq}{178\xspace}
\newcommand{\simNqMC}{98\xspace}
\newcommand{\simNqNum}{80\xspace}
\newcommand{\simNdropped}{2\xspace}
\newcommand{\simNmedianControl}{119\xspace}
\newcommand{\simNpeopleControl}{236\xspace}
\newcommand{\simNplayersAll}{1,740\xspace}
\newcommand{\simXControl}{60.8\xspace}
\newcommand{\simRhoControl}{0.23\xspace}
\newcommand{\simSameWrongControl}{45.9\xspace}
\newcommand{\simXConsensus}{71.8\xspace}
\newcommand{\simRhoConsensus}{0.57\xspace}
\newcommand{\simSameWrongConsensus}{80.8\xspace}
\newcommand{\cbSameWrong}{41.8\xspace}
\newcommand{\lmCbNmodels}{6\xspace}
\newcommand{\lmCbRho}{0.74\xspace}
\newcommand{\lmCbRhoMin}{0.63\xspace}
\newcommand{\lmCbRhoMax}{0.85\xspace}
\newcommand{\lmCbRetryOne}{11.2\xspace}
\newcommand{\lmCbPersonOne}{56.9\xspace}
\newcommand{\lmCbPersonaOne}{13.2\xspace}
\newcommand{\lmCbReorderOne}{28.6\xspace}
\newcommand{\lmCbOtherOne}{32.4\xspace}
\newcommand{\lmCbRetryThree}{5.5\xspace}
\newcommand{\lmCbPersonThree}{57.3\xspace}
\newcommand{\lmCbSameWrong}{82.0\xspace}
\newcommand{\lmCbConfErr}{60.7\xspace}
\newcommand{\lmCbPeopleConfErr}{58.5\xspace}
\newcommand{\lmCbAuc}{0.69\xspace}
\newcommand{\lmCbModeErr}{55.3\xspace}
\newcommand{\lmCbCrossCorr}{0.27\xspace}
\newcommand{\lmCbPersonaCorr}{0.71\xspace}
\newcommand{\lmCbOrderCorr}{0.35\xspace}
\newcommand{\lmCbResampleRho}{0.74\xspace}
\newcommand{\lmCbPersonBeatsOther}{6\xspace}
\newcommand{\lmCbPersonBeatsReorder}{6\xspace}
\newcommand{\lmCbVoteMixed}{48.1\xspace}
\newcommand{\lmCbVoteSixPeople}{71.7\xspace}
\newcommand{\lmCrNmodels}{6\xspace}
\newcommand{\lmCrRho}{0.83\xspace}
\newcommand{\lmCrRetryOne}{11.4\xspace}
\newcommand{\lmCrPersonOne}{49.1\xspace}
\newcommand{\lmCrPersonaOne}{12.9\xspace}
\newcommand{\lmCrReorderOne}{27.9\xspace}
\newcommand{\lmCrOtherOne}{36.7\xspace}
\newcommand{\lmCrRetryThree}{5.2\xspace}
\newcommand{\lmCrPersonThree}{48.4\xspace}
\newcommand{\lmCrSameWrong}{84.8\xspace}
\newcommand{\lmCrConfErr}{65.2\xspace}
\newcommand{\lmCrPeopleConfErr}{48.3\xspace}
\newcommand{\lmCrAuc}{0.83\xspace}
\newcommand{\lmCrModeErr}{31.5\xspace}
\newcommand{\lmCrCrossCorr}{0.45\xspace}
\newcommand{\lmCrPersonaCorr}{0.82\xspace}
\newcommand{\lmCrOrderCorr}{0.58\xspace}
\newcommand{\lmCrResampleRho}{0.83\xspace}
\newcommand{\lmCrPersonBeatsOther}{6\xspace}
\newcommand{\lmCrPersonBeatsReorder}{6\xspace}
\newcommand{\lmCrVoteMixed}{75.6\xspace}
\newcommand{\lmCrVoteSixPeople}{73.5\xspace}
\newcommand{\lmLetterMass}{0.98\xspace}
\newcommand{\rbCbMinGapOne}{40.4\xspace}
\newcommand{\rbCbGapOne}{45.6\xspace}
\newcommand{\rbCbGapOneLo}{42.8\xspace}
\newcommand{\rbCbGapOneHi}{48.5\xspace}
\newcommand{\rbCbMathGapOne}{39.6\xspace}
\newcommand{\rbCbMathGapOneLo}{35.5\xspace}
\newcommand{\rbCbMathGapOneHi}{43.7\xspace}
\newcommand{\rbCrMinGapOne}{30.0\xspace}
\newcommand{\rbCrGapOne}{37.6\xspace}
\newcommand{\rbCrGapOneLo}{31.6\xspace}
\newcommand{\rbCrGapOneHi}{43.4\xspace}
\newcommand{\rbCrNiGapOne}{37.3\xspace}
\newcommand{\rbCrNiGapOneLo}{31.0\xspace}
\newcommand{\rbCrNiGapOneHi}{43.5\xspace}
\newcommand{\simNoiseSharePeople}{87\xspace}
\newcommand{\simNoiseShareConsensus}{59\xspace}
\newcommand{\simNoiseShareModels}{26\xspace}
\newcommand{\simNoiseShareModelsMin}{4\xspace}
\newcommand{\simNoiseShareModelsMax}{52\xspace}
\newcommand{\simMseRatioPeopleTwenty}{17\xspace}
\newcommand{\simMseRatioModelsTwenty}{76\xspace}
\newcommand{\simMsePeopleOne}{3.49\xspace}
\newcommand{\simMsePeopleTwenty}{0.60\xspace}
\newcommand{\simMseModelsOne}{0.93\xspace}
\newcommand{\simMseModelsTwenty}{0.59\xspace}
\newcommand{\simFarN}{79\xspace}
\newcommand{\simFarCrowdCloser}{94\xspace}
\newcommand{\fbNmNq}{312\xspace}
\newcommand{\fbZeroOne}{24.4\xspace}
\newcommand{\fbFewOne}{55.7\xspace}
\newcommand{\fbLlamaOne}{35.0\xspace}
\newcommand{\fbNeffOne}{64.6\xspace}
\newcommand{\fbPMinusFewOne}{\ensuremath{-}4.6\xspace}
\newcommand{\fbPMinusFewOneLo}{\ensuremath{-}13.6\xspace}
\newcommand{\fbPMinusFewOneHi}{4.2\xspace}
\newcommand{\fbFewThree}{60.0\xspace}
\newcommand{\fbNeffThree}{43.0\xspace}
\newcommand{\fbPMinusFewThree}{\ensuremath{-}4.1\xspace}
\newcommand{\fbPMinusFewThreeLo}{\ensuremath{-}14.7\xspace}
\newcommand{\fbPMinusFewThreeHi}{6.6\xspace}
\newcommand{\fbGrowth}{18.2\xspace}
\newcommand{\fbGrowthLo}{13.1\xspace}
\newcommand{\fbGrowthHi}{24.3\xspace}
\newcommand{\fbNmRetryOne}{31.6\xspace}
\newcommand{\fbNmPersonOne}{33.9\xspace}
\newcommand{\fbNmPMinusRetryOne}{2.3\xspace}
\newcommand{\fbNmPMinusRetryOneLo}{\ensuremath{-}8.7\xspace}
\newcommand{\fbNmPMinusRetryOneHi}{12.2\xspace}
\newcommand{\fbNmRetryThree}{13.4\xspace}
\newcommand{\fbNmFewThree}{37.9\xspace}
\newcommand{\fbNmPersonThree}{34.2\xspace}
\newcommand{\fbNmPMinusRetryThree}{20.8\xspace}
\newcommand{\fbNmPMinusRetryThreeLo}{10.5\xspace}
\newcommand{\fbNmPMinusRetryThreeHi}{29.5\xspace}
\newcommand{\fbNmGrowth}{18.4\xspace}
\newcommand{\fbNmGrowthLo}{13.0\xspace}
\newcommand{\fbNmGrowthHi}{24.5\xspace}
\newcommand{\fbMathGrowth}{17.3\xspace}
\newcommand{\fbMathGrowthLo}{12.2\xspace}
\newcommand{\fbMathGrowthHi}{23.2\xspace}
\newcommand{\fbLfirstGpt}{76.6\xspace}
\newcommand{\fbLfirstPerson}{50.6\xspace}
\newcommand{\lgAccGfree}{87.0\xspace}
\newcommand{\lgPenGfree}{66.2\xspace}
\newcommand{\lgPenGzero}{44.1\xspace}
\newcommand{\lgPenGfew}{15.3\xspace}
\newcommand{\lgPenPerson}{7.6\xspace}
\newcommand{\dcPenGap}{58.6\xspace}
\newcommand{\dcAccGapAbs}{28.3\xspace}
\newcommand{\mkAn}{16\xspace}
\newcommand{\mkAPeople}{77.2\xspace}
\newcommand{\mkAFree}{6.8\xspace}
\newcommand{\mkAZero}{1.0\xspace}
\newcommand{\mkAFew}{87.0\xspace}
\newcommand{\mkBn}{26\xspace}
\newcommand{\mkBPeople}{73.8\xspace}
\newcommand{\mkBFree}{82.2\xspace}
\newcommand{\mkBZero}{88.4\xspace}
\newcommand{\mkBFew}{56.1\xspace}
\newcommand{\mkCn}{16\xspace}
\newcommand{\mkCPeople}{73.4\xspace}
\newcommand{\mkCFree}{99.5\xspace}
\newcommand{\mkCZero}{100.0\xspace}
\newcommand{\mkCFew}{86.6\xspace}
\newcommand{\mkDn}{26\xspace}
\newcommand{\mkDPeople}{73.0\xspace}
\newcommand{\mkDFree}{85.3\xspace}
\newcommand{\mkDZero}{78.1\xspace}
\newcommand{\mkDFew}{96.8\xspace}
\newcommand{\fbMoralShareGap}{95.8\xspace}
\newcommand{\fbMoralShareWeight}{45.5\xspace}
\newcommand{\fbMoralAShareGap}{72.0\xspace}
\newcommand{\fbCompPerson}{51.9\xspace}
\newcommand{\fbCompRetry}{9.4\xspace}
\newcommand{\fbPhysNeffOne}{3.7\xspace}
\newcommand{\bsSixShare}{2.0\xspace}
\newcommand{\bsSixPerson}{34.4\xspace}
\newcommand{\bsSixPersonLo}{27.8\xspace}
\newcommand{\bsSixPersonHi}{41.0\xspace}
\newcommand{\bsSixNeff}{18\xspace}
\newcommand{\ecRatioOne}{2.5\xspace}
\newcommand{\ecRatioThree}{7.6\xspace}
\newcommand{\ecRatioTen}{27.4\xspace}
\newcommand{\phOneNq}{376\xspace}
\newcommand{\phOnePersonOne}{49.9\xspace}
\newcommand{\phOnePersonThree}{55.2\xspace}
\newcommand{\cbNphaseOne}{1,928\xspace}
\newcommand{\cbNphaseTwo}{2,903\xspace}
\newcommand{\cbNcomplete}{388\xspace}
\newcommand{\cbNshort}{8\xspace}
\newcommand{\soCbRetryFlagWrong}{27.0\xspace}
\newcommand{\soCbRetryFlagRight}{15.0\xspace}
\newcommand{\soCbRetryErrAgreed}{51.9\xspace}
\newcommand{\soCbPersonaErrAgreed}{51.4\xspace}
\newcommand{\soCbReorderErrAgreed}{44.5\xspace}
\newcommand{\soCbOtherErrAgreed}{42.2\xspace}
\newcommand{\soCbPersonFlagWrong}{82.8\xspace}
\newcommand{\soCbPersonFlagRight}{39.1\xspace}
\newcommand{\soCbPersonErrAgreed}{26.5\xspace}
\newcommand{\soCbFirstErr}{55.7\xspace}
\newcommand{\soCbDiffFlagWrong}{55.8\xspace}
\newcommand{\soCbDiffFlagWrongLo}{54.0\xspace}
\newcommand{\soCbDiffFlagWrongHi}{57.7\xspace}
\newcommand{\tmCbRetryOnlyThree}{19.7\xspace}
\newcommand{\tmCbRetryOnlyThreeMax}{23.7\xspace}
\newcommand{\tmCbBothThree}{27.1\xspace}
\newcommand{\tmCbFirstThree}{38.7\xspace}
\newcommand{\tmCbFirstMain}{44.3\xspace}
\newcommand{\bsOpenCbPerson}{55.4\xspace}
\newcommand{\bsOpenCbLo}{50.3\xspace}
\newcommand{\bsOpenCbHi}{60.5\xspace}
\newcommand{\soCrRetryFlagWrong}{24.6\xspace}
\newcommand{\soCrRetryErrAgreed}{27.3\xspace}
\newcommand{\soCrPersonFlagWrong}{76.2\xspace}
\newcommand{\soCrPersonErrAgreed}{14.3\xspace}
\newcommand{\soCrFirstErr}{32.1\xspace}
\newcommand{\soCrDiffFlagWrong}{51.7\xspace}
\newcommand{\soCrDiffFlagWrongLo}{47.5\xspace}
\newcommand{\soCrDiffFlagWrongHi}{55.8\xspace}
\newcommand{\tmCrRetryOnlyThree}{18.2\xspace}
\newcommand{\tmCrRetryOnlyThreeMax}{23.3\xspace}
\newcommand{\tmCrBothThree}{33.9\xspace}
\newcommand{\tmCrFirstThree}{56.1\xspace}
\newcommand{\tmCrFirstMain}{67.9\xspace}
\newcommand{\bsOpenCrPerson}{41.2\xspace}
\newcommand{\bsOpenCrLo}{29.2\xspace}
\newcommand{\bsOpenCrHi}{55.5\xspace}
\newcommand{\scCtrlCtrl}{46.6\xspace}
\newcommand{\scCtrlCons}{54.5\xspace}
\newcommand{\scCtrlRecent}{55.8\xspace}
\newcommand{\scCtrlConf}{51.9\xspace}
\newcommand{\scConsCtrl}{36.8\xspace}
\newcommand{\scConsCons}{30.7\xspace}
\newcommand{\scConsRecent}{41.0\xspace}
\newcommand{\scConsConf}{35.7\xspace}
\newcommand{\scRecentCtrl}{37.4\xspace}
\newcommand{\scRecentCons}{39.8\xspace}
\newcommand{\scRecentRecent}{40.4\xspace}
\newcommand{\scRecentConf}{35.6\xspace}
\newcommand{\scConfCtrl}{35.9\xspace}
\newcommand{\scConfCons}{38.3\xspace}
\newcommand{\scConfRecent}{39.4\xspace}
\newcommand{\scConfConf}{26.0\xspace}
\newcommand{\scAiCtrl}{49.1\xspace}
\newcommand{\scAiCons}{55.6\xspace}
\newcommand{\scAiRecent}{58.5\xspace}
\newcommand{\scAiConf}{53.8\xspace}
\newcommand{\scInter}{14.0\xspace}
\newcommand{\scInterLo}{11.2\xspace}
\newcommand{\scInterHi}{16.8\xspace}
\newcommand{\scNq}{98\xspace}
\newcommand{\ciNq}{307\xspace}
\newcommand{\ciXPeople}{57.6\xspace}
\newcommand{\ciVoteThreePeople}{64.3\xspace}
\newcommand{\ciVoteNinePeople}{73.4\xspace}
\newcommand{\ciCovFivePeople}{94.2\xspace}
\newcommand{\ciCovTenPeople}{98.9\xspace}
\newcommand{\ciXG}{88.1\xspace}
\newcommand{\ciVoteNineGLo}{88.8\xspace}
\newcommand{\ciVoteNineGHi}{90.7\xspace}
\newcommand{\ciCovFiveG}{93.5\xspace}
\newcommand{\ciCovTenG}{94.7\xspace}
\newcommand{\ciXL}{64.5\xspace}
\newcommand{\ciVoteNineLLo}{64.2\xspace}
\newcommand{\ciVoteNineLHi}{72.0\xspace}
\newcommand{\simMseRatioModelsTwentyPooled}{63\xspace}
\newcommand{\simFarSplitN}{78\xspace}
\newcommand{\simFarSplitCloser}{85\xspace}
\newcommand{\simNoiseSharePeopleWide}{92\xspace}
\newcommand{\simNoiseShareModelsWide}{36\xspace}
\newcommand{\asDiffOne}{2.9\xspace}
\newcommand{\asDiffOneLo}{\ensuremath{-}2.7\xspace}
\newcommand{\asDiffOneHi}{8.7\xspace}
\newcommand{\asDiffThree}{\ensuremath{-}3.0\xspace}
\newcommand{\asDiffThreeLo}{\ensuremath{-}8.8\xspace}
\newcommand{\asDiffThreeHi}{2.9\xspace}
\newcommand{\wpPairs}{123\xspace}
\newcommand{\wpRW}{19\xspace}
\newcommand{\wpWR}{13\xspace}
\newcommand{\wpAlone}{50.4\xspace}
\newcommand{\wpWithAI}{45.5\xspace}
\newcommand{\vpFreeAttempts}{1.00\xspace}
\newcommand{\vpFreeRefer}{13.0\xspace}
\newcommand{\vpFreeFinal}{93.6\xspace}
\newcommand{\vpFreePersonRef}{51.1\xspace}
\newcommand{\vpFreeFreeAttempts}{1.13\xspace}
\newcommand{\vpFreeFreeRefer}{10.3\xspace}
\newcommand{\vpFreeFreeFinal}{95.3\xspace}
\newcommand{\vpFreeFreePersonRef}{53.9\xspace}
\newcommand{\vpFreeFewAttempts}{1.13\xspace}
\newcommand{\vpFreeFewRefer}{5.8\xspace}
\newcommand{\vpFreeFewFinal}{96.4\xspace}
\newcommand{\vpFreeFewPersonRef}{37.9\xspace}
\newcommand{\vpFreeThreeAttempts}{1.23\xspace}
\newcommand{\vpFreeThreeRefer}{9.2\xspace}
\newcommand{\vpFreeThreeFinal}{96.0\xspace}
\newcommand{\vpFreeThreePersonRef}{55.9\xspace}
\newcommand{\vpFreeFewFreeAttempts}{1.19\xspace}
\newcommand{\vpFreeFewFreeRefer}{4.3\xspace}
\newcommand{\vpFreeFewFreeFinal}{97.3\xspace}
\newcommand{\vpFreeFewFreePersonRef}{37.7\xspace}
\newcommand{\swReferAbs}{4.5\xspace}
\newcommand{\swReferAbsLo}{2.4\xspace}
\newcommand{\swReferAbsHi}{6.8\xspace}
\newcommand{\swFinal}{1.2\xspace}
\newcommand{\swFinalLo}{0.4\xspace}
\newcommand{\swFinalHi}{2.0\xspace}
\newcommand{\swPersonRefAbs}{16.0\xspace}
\newcommand{\swPersonRefAbsLo}{8.9\xspace}
\newcommand{\swPersonRefAbsHi}{23.3\xspace}
\newcommand{\swNmFinal}{0.3\xspace}
\newcommand{\swNmFinalLo}{\ensuremath{-}0.4\xspace}
\newcommand{\swNmFinalHi}{1.0\xspace}
\newcommand{\capTenZero}{3\xspace}
\newcommand{\capTenTen}{4\xspace}
\newcommand{\capThreeZero}{1\xspace}
\newcommand{\capThirtyZero}{7\xspace}
\newcommand{\omrGM}{0.208\xspace}
\newcommand{\omrEph}{0.124\xspace}
\newcommand{\hcCbWorkload}{21.7\xspace}
\newcommand{\hcCbSingle}{44.3\xspace}
\newcommand{\hcCbDisagree}{49.9\xspace}
\newcommand{\hcCbRandom}{47.8\xspace}
\newcommand{\hcCbConf}{49.6\xspace}
\newcommand{\hcCbRetryFlagAll}{21.7\xspace}
\newcommand{\hcCbPersonFlagAll}{63.5\xspace}
\newcommand{\hoCbFail}{39.2\xspace}
\newcommand{\hoCbPerson}{56.8\xspace}
\newcommand{\hoCbGain}{\ensuremath{-}0.1\xspace}
\newcommand{\hoCbGainLo}{\ensuremath{-}3.1\xspace}
\newcommand{\hoCbGainHi}{2.1\xspace}
\newcommand{\bsOpenCbChanceW}{25.0\xspace}
\newcommand{\hcCrWorkload}{12.1\xspace}
\newcommand{\hcCrSingle}{67.9\xspace}
\newcommand{\hcCrDisagree}{70.3\xspace}
\newcommand{\hcCrRandom}{67.3\xspace}
\newcommand{\hcCrConf}{70.8\xspace}
\newcommand{\hcCrRetryPrec}{67.8\xspace}
\newcommand{\hcCrPersonPrec}{51.2\xspace}
\newcommand{\hoCrFail}{42.6\xspace}
\newcommand{\hoCrPerson}{48.9\xspace}
\newcommand{\hoCrGain}{3.5\xspace}
\newcommand{\hoCrGainLo}{\ensuremath{-}5.3\xspace}
\newcommand{\hoCrGainHi}{11.2\xspace}
\newcommand{\bsOpenCrChanceW}{22.1\xspace}
\newcommand{\bsOpenCbGpt}{84.5\xspace}
\newcommand{\bsOpenCbGptMinus}{29.1\xspace}
\newcommand{\bsOpenCbGptMinusLo}{21.8\xspace}
\newcommand{\bsOpenCbGptMinusHi}{36.1\xspace}
\newcommand{\opOlmoPen}{\ensuremath{-}10.8\xspace}
\newcommand{\opOlmoNmThree}{39.9\xspace}
\newcommand{\opGemmaNmThree}{43.8\xspace}
\newcommand{\opMistralPen}{5.2\xspace}
\newcommand{\opOlmoA}{78.0\xspace}
\newcommand{\opOlmoAwrong}{74.6\xspace}
\newcommand{\armNq}{378\xspace}
\newcommand{\armOneAF}{54.8\xspace}
\newcommand{\armOneDirect}{54.8\xspace}
\newcommand{\armOneDiff}{0.0\xspace}
\newcommand{\armOneLo}{\ensuremath{-}8.9\xspace}
\newcommand{\armOneHi}{8.4\xspace}
\newcommand{\ccConsGap}{\ensuremath{-}0.3\xspace}
\newcommand{\ccConsGapLo}{\ensuremath{-}2.2\xspace}
\newcommand{\ccConsGapHi}{1.6\xspace}
\newcommand{\ccConsShareSame}{74\xspace}
\newcommand{\ccConsNqBoth}{83\xspace}
\newcommand{\ccRecentSame}{31.5\xspace}
\newcommand{\ccRecentDiff}{44.7\xspace}
\newcommand{\ccRecentGap}{\ensuremath{-}13.2\xspace}
\newcommand{\ccRecentGapLo}{\ensuremath{-}18.2\xspace}
\newcommand{\ccRecentGapHi}{\ensuremath{-}8.3\xspace}
\newcommand{\ccRecentRepSame}{56.4\xspace}
\newcommand{\ccRecentRepDiff}{33.2\xspace}
\newcommand{\ccRecentNqBoth}{92\xspace}
\newcommand{\ccConfGap}{\ensuremath{-}2.1\xspace}
\newcommand{\ccConfGapLo}{\ensuremath{-}3.9\xspace}
\newcommand{\ccConfGapHi}{\ensuremath{-}0.4\xspace}
\newcommand{\ccConfNqBoth}{75\xspace}
\newcommand{\ccConfRepGap}{4.8\xspace}
\newcommand{\ccConfRepGapLo}{2.5\xspace}
\newcommand{\ccConfRepGapHi}{7.0\xspace}
\newcommand{\phOnePooledOne}{51.0\xspace}
\newcommand{\bsSixPerHundred}{0.68\xspace}
\newcommand{\scCtrlRecentGain}{9.3\xspace}
\newcommand{\scRecentRecentGain}{3.0\xspace}
\newcommand{\scCtrlConfGain}{5.4\xspace}
\newcommand{\scConfConfGain}{\ensuremath{-}9.8\xspace}
\newcommand{\dyPmcThree}{30.9\xspace}
\newcommand{\dyPmcThreeLo}{22.8\xspace}
\newcommand{\dyPmcThreeHi}{38.5\xspace}
\newcommand{\dyBtB}{0.11\xspace}
\newcommand{\dyBtObsThree}{55.9\xspace}
\newcommand{\dyBtFcThree}{49.6\xspace}
\newcommand{\dyBtDevThree}{6.3\xspace}
\newcommand{\dyBtDevThreeLo}{3.6\xspace}
\newcommand{\dyBtDevThreeHi}{9.6\xspace}
\newcommand{\dyBtSplitOrderOne}{100\xspace}
\newcommand{\dyBtSplitOrderThree}{100\xspace}
\newcommand{\dyBtSplitDevThree}{6.4\xspace}
\newcommand{\dyNmGrowthPerson}{18.4\xspace}
\newcommand{\dyNmGrowthChance}{18.2\xspace}
\newcommand{\dyNmPmcThree}{9.2\xspace}
\newcommand{\dyNmPmcThreeLo}{1.4\xspace}
\newcommand{\dyNmPmcThreeHi}{18.2\xspace}
\newcommand{\dyNmBtB}{0.35\xspace}
\newcommand{\dyNmBtObsThree}{34.2\xspace}
\newcommand{\dyNmBtFcThree}{27.6\xspace}
\newcommand{\dyNmBtDevThree}{6.6\xspace}
\newcommand{\dyNmBtDevThreeLo}{2.6\xspace}
\newcommand{\dyNmBtDevThreeHi}{11.6\xspace}
\newcommand{\dyNmBtSplitOrderOne}{50\xspace}
\newcommand{\dyNmBtSplitOrderThree}{100\xspace}
\newcommand{\dyNmBtSplitDevThree}{6.9\xspace}
\newcommand{\dyMathPmcThree}{6.2\xspace}
\newcommand{\dyMathPmcThreeLo}{\ensuremath{-}0.8\xspace}
\newcommand{\dyMathPmcThreeHi}{13.3\xspace}
\newcommand{\dyMathBtObsThree}{31.2\xspace}
\newcommand{\dyMathBtFcThree}{24.6\xspace}
\newcommand{\dyMathBtDevThree}{6.5\xspace}
\newcommand{\dyMathBtDevThreeLo}{2.8\xspace}
\newcommand{\dyMathBtDevThreeHi}{11.6\xspace}
\newcommand{\dyMathBtSplitOrderOne}{41\xspace}
\newcommand{\dyMathBtSplitOrderThree}{98\xspace}
\newcommand{\dyMathBtSplitDevThree}{6.5\xspace}
\newcommand{\dyLlBtDevThree}{\ensuremath{-}0.8\xspace}
\newcommand{\dyLlBtDevThreeLo}{\ensuremath{-}2.2\xspace}
\newcommand{\dyLlBtDevThreeHi}{0.7\xspace}
\newcommand{\dyLlNmBtDevThree}{1.5\xspace}
\newcommand{\dyLlNmBtDevThreeLo}{0.1\xspace}
\newcommand{\dyLlNmBtDevThreeHi}{3.1\xspace}
\newcommand{\imRetryQ}{20.8\xspace}
\newcommand{\imRetryQh}{12.4\xspace}
\newcommand{\imFewQ}{55.7\xspace}
\newcommand{\imFewQh}{21.4\xspace}
\newcommand{\imFewOverlapH}{34.3\xspace}
\newcommand{\dyOpCbDevThree}{0.8\xspace}
\newcommand{\dyOpCbPmc}{32.3\xspace}
\newcommand{\dyOpCbGrowthPerson}{6.2\xspace}
\newcommand{\dyOpCbGrowthChance}{5.7\xspace}
\newcommand{\dyOpCbNPos}{6\xspace}
\newcommand{\dyOpCrDevThree}{0.7\xspace}
\newcommand{\dyOpCrPmc}{27.0\xspace}
\newcommand{\hcPerHundredFreeFree}{5.6\xspace}
\newcommand{\hcPerHundredFreeFew}{2.2\xspace}
\newcommand{\rzSamples}{10\xspace}
\newcommand{\rzMaxTokens}{320\xspace}
\newcommand{\rzLCbNq}{120\xspace}
\newcommand{\rzLCbX}{60.5\xspace}
\newcommand{\rzLCbRho}{0.51\xspace}
\newcommand{\rzLCbRetryOne}{29.7\xspace}
\newcommand{\rzLCbPersonOne}{51.0\xspace}
\newcommand{\rzLCbRetryThree}{14.2\xspace}
\newcommand{\rzLCbPersonThree}{45.7\xspace}
\newcommand{\rzLCbSameWrong}{75.8\xspace}
\newcommand{\rzLCrNq}{98\xspace}
\newcommand{\rzLCrX}{71.8\xspace}
\newcommand{\rzLCrRho}{0.51\xspace}
\newcommand{\rzLCrRetryOne}{35.3\xspace}
\newcommand{\rzLCrPersonOne}{48.6\xspace}
\newcommand{\rzLCrRetryThree}{19.9\xspace}
\newcommand{\rzLCrPersonThree}{46.1\xspace}
\newcommand{\rzLCrSameWrong}{77.0\xspace}
\newcommand{\rzQCbRetryOne}{13.6\xspace}
\newcommand{\rzQCbPersonOne}{51.8\xspace}
\newcommand{\rzQCbRetryThree}{6.4\xspace}
\newcommand{\rzQCbPersonThree}{49.0\xspace}
\newcommand{\rzQCrRetryOne}{29.5\xspace}
\newcommand{\rzQCrPersonOne}{44.9\xspace}
\newcommand{\rzQCrRetryThree}{11.7\xspace}
\newcommand{\rzQCrPersonThree}{43.5\xspace}
\newcommand{\cdSlopeZero}{0.11\xspace}
\newcommand{\cdSlopeZeroLo}{0.03\xspace}
\newcommand{\cdSlopeZeroHi}{0.21\xspace}
\newcommand{\cdSlopeOne}{\ensuremath{-}0.29\xspace}
\newcommand{\cdSlopeOneLo}{\ensuremath{-}0.47\xspace}
\newcommand{\cdSlopeOneHi}{\ensuremath{-}0.11\xspace}
\newcommand{\cdSlopeThree}{\ensuremath{-}0.64\xspace}
\newcommand{\cdSlopeThreeLo}{\ensuremath{-}1.02\xspace}
\newcommand{\cdSlopeThreeHi}{\ensuremath{-}0.22\xspace}
\newcommand{\cdNmSlopeZero}{0.35\xspace}
\newcommand{\cdNmSlopeZeroLo}{0.23\xspace}
\newcommand{\cdNmSlopeZeroHi}{0.47\xspace}
\newcommand{\cdNmPersonZero}{54.5\xspace}
\newcommand{\cdNmSlopeOne}{0.01\xspace}
\newcommand{\cdNmSlopeOneLo}{\ensuremath{-}0.19\xspace}
\newcommand{\cdNmSlopeOneHi}{0.20\xspace}
\newcommand{\cdNmSdHOne}{16.4\xspace}
\newcommand{\cdNmSdHOneLo}{9.2\xspace}
\newcommand{\cdNmSdHOneHi}{21.1\xspace}
\newcommand{\cdNmPersonOne}{33.9\xspace}
\newcommand{\cdNmRetryOne}{31.6\xspace}
\newcommand{\cdNmNeffOne}{41\xspace}
\newcommand{\cdNmSlopeThree}{\ensuremath{-}0.05\xspace}
\newcommand{\cdNmSlopeThreeLo}{\ensuremath{-}0.46\xspace}
\newcommand{\cdNmSlopeThreeHi}{0.28\xspace}
\newcommand{\cdNmPersonThree}{34.2\xspace}
\newcommand{\cdNmRetryThree}{13.4\xspace}
\newcommand{\cdNmNeffThree}{21\xspace}
\newcommand{\cdNmSlopeChangeOne}{\ensuremath{-}0.34\xspace}
\newcommand{\cdNmSlopeChangeOneLo}{\ensuremath{-}0.52\xspace}
\newcommand{\cdNmSlopeChangeOneHi}{\ensuremath{-}0.16\xspace}
\newcommand{\cdNmPersonDropOne}{20.6\xspace}
\newcommand{\cdMathSlopeZero}{0.42\xspace}
\newcommand{\cdMathSlopeOne}{0.08\xspace}
\newcommand{\cdMathSlopeThree}{0.08\xspace}
\newcommand{\cdLlSlopeZero}{0.23\xspace}
\newcommand{\cdLlSlopeOne}{0.25\xspace}
\newcommand{\cdLlSlopeOneLo}{0.15\xspace}
\newcommand{\cdLlSlopeOneHi}{0.36\xspace}
\newcommand{\cdLlPersonOne}{50.6\xspace}
\newcommand{\cdLlSlopeThree}{0.41\xspace}
\newcommand{\cdLlSlopeThreeLo}{0.20\xspace}
\newcommand{\cdLlSlopeThreeHi}{0.61\xspace}
\newcommand{\cdLlPersonThree}{46.9\xspace}
\newcommand{\cdOpCbSlopeZero}{0.06\xspace}
\newcommand{\cdOpCbSlopeOne}{\ensuremath{-}0.05\xspace}
\newcommand{\cdOpCbNPosOne}{2\xspace}
\newcommand{\cdOpCbSlopeThree}{\ensuremath{-}0.11\xspace}
\newcommand{\cdOpCbNPosThree}{3\xspace}
\newcommand{\cdOpCrSlopeZero}{0.21\xspace}
\newcommand{\cdOpCrSlopeOne}{0.10\xspace}
\newcommand{\cdOpCrNPosOne}{6\xspace}
\newcommand{\cdOpCrSlopeThree}{0.07\xspace}
\newcommand{\cdOpCrNPosThree}{4\xspace}
\newcommand{\cdIxRsq}{20\xspace}
\newcommand{\cdIxSpecShareOne}{79\xspace}
\newcommand{\cdIxSpecShareOneLo}{70\xspace}
\newcommand{\cdIxSpecShareOneHi}{89\xspace}
\newcommand{\cdIxRsqIso}{2\xspace}
\newcommand{\cdIxSpecShareOneIso}{97\xspace}
\newcommand{\cdIxSpecShareOneIsoLo}{94\xspace}
\newcommand{\cdIxSpecShareOneIsoHi}{99\xspace}
\newcommand{\cdIxNmPersonCommonOne}{13.7\xspace}
\newcommand{\cdIxNmPersonCommonOneIso}{3.6\xspace}
\newcommand{\cdMoralShareCovOne}{99\xspace}
\newcommand{\cdMoralShareCovThree}{87\xspace}
\newcommand{\cdIxCalibMax}{1.1\xspace}
\newcommand{\nmBase}{40\xspace}
\newcommand{\nmPersona}{8\xspace}

\title{Ask the LLM Again or Ask Someone Else?\\How Repeated Failures of Large Language\\Models Change the Value of Human Review}

\author{
  Zihan Chen \\
  Stevens Institute of Technology \\
  Hoboken, NJ, USA \\
  \texttt{zchen61@stevens.edu} \\
  \And
  Di Mu \\
  Northeastern University \\
  Seattle, WA, USA \\
  \texttt{mu.d@northeastern.edu} \\
}

\begin{document}
\maketitle

\begin{abstract}
When a large language model (LLM) gives a wrong answer, the usual fix is to ask it again. Self-consistency, voting and retries rest on repeated calls to one model, often in place of human review. Research on human-AI complementarity shows that a person who is less accurate than an AI can still add value. We ask how much a person adds once the AI has failed. Repeated calls to one model make correlated errors, so a question the model got wrong once is likely to defeat it again. Whether a human in the loop does better depends on why the question is hard: hard for everyone, or hard for this model as it was prompted. We study ChatBench (\cbNq questions answered by \cbNpeople people, GPT-4o and Llama-3.1-8B), a wisdom-of-crowds game, and six open models. On a fresh question GPT-4o is right \gX\% of the time and a random person \hX\%. After one wrong GPT-4o answer, another call is right \gNextOne\% of the time and a person \gPersonOne\%. After three, the figures are \gNextThree\% and \gPersonThree\%. In mathematics another call and a person are tied after one wrong answer (\mathGNextOne\% and \mathGPersonOne\%), and the person leads after three (\mathGNextThree\% and \mathGPersonThree\%). GPT-4o's first failure marks a harder question, but its further failures mark the model. The questions it fails most persistently are easier for people, which no common difficulty scale can produce. After a failure, a second source is worth its accuracy minus its overlap with the failed answer. GPT-4o asked in a different way, with solved examples, checks its own failures about as well as a person; the open models' personas and higher-temperature retries do not. In the game, players shown the same earlier answers as a failed player were worse checks. When a test confirms a failure, changing the second attempt beats repeating it. Without such a test, a retry disagrees with \soCbRetryFlagWrong\% of an open model's wrong answers and a person with \soCbPersonFlagWrong\%. Average accuracy is a poor guide to the value of human review.
\end{abstract}


\section{Introduction}
\label{sec:intro}

When a chatbot gives an answer that looks wrong, a common remedy is to ask it again. The same reflex runs through the systems that firms build on large language models. Self-consistency samples several answers and keeps the most frequent one \citep{wang2023selfconsistency}. Compound systems call a model many times and vote \citep{chen2024morecalls,li2024moreagents}. Teams of agents debate before they settle on an answer \citep{du2024debate}, and a second model is asked to review the first one's output. Each of these designs replaces a human check with more machine output. The premise is easy to state. Modern models answer many questions more accurately than a typical person does, so the more accurate source should do the checking and the costly person can leave the loop.

Whether that premise holds depends on what a failure says about the question, and two forces pull in opposite directions. If the questions that defeat a model are hard for any solver, its failures leave work that no one does well. Designs that aggregate several outputs of the strongest model \citep{li2025selfmoa}, pool repeated responses to the same question \citep{yahav2026aqer}, or give the final say to the highest-quality source \citep{zhong2026integration} may then lose little by leaving the person out. Other questions defeat a model because of how it was built or asked, that is, because of its protocol: the model together with its prompt, answer format and decoding settings. On such questions its failures single out its own blind spots, and a person, who brings knowledge the model lacks \citep{fugener2021borgs,hemmer2025complementarity}, or a source built differently keeps its accuracy there. Research on human-AI complementarity has measured which tasks people and AI do better over a fixed set of tasks \citep{fugener2026roles}. It has not asked how that comparative advantage changes as a system learns that its AI has failed, although each failure changes which questions remain. This paper asks:

\begin{quote}
\emph{After an AI answer has failed, once or repeatedly, is a person more likely to be right than another call to the same AI, even when the person is less accurate than the AI on a first answer? How does the answer change as failures accumulate, and what decides which source a system should use next?}
\end{quote}

We answer with two public data sets in which the same questions were answered by many people and many times by AI. ChatBench \citep{chang2025chatbench} pairs \cbNq multiple-choice questions in mathematics, physics and moral reasoning with the unaided answers of \cbNpeople people. It also stores up to \cbRuns answers per question from each of two models, GPT-4o and Llama-3.1-8B, each asked in three ways. The wisdom-of-crowds game of \citet{simoiu2019wisdom} pairs \simNq text questions, multiple-choice and numeric, with a median of \simNmedianControl answers per question from players who saw no one else's answer. Other players were randomly assigned to see earlier players' answers before they answered. To these we add six open models from six developers, whose answer distributions over the options we compute exactly for every multiple-choice question under several prompts and temperatures. The chances of success after a failure are built from per-question terms that are unbiased for the population quantities, so the limited number of stored answers per question does not tilt the comparison toward either source. Every comparison holds the failed questions fixed.

The answer to the first question is yes, and it depends on the failures. On a first answer, GPT-4o is right \gX\% of the time and a randomly drawn person \hX\%. But two calls to GPT-4o on the same question succeed or fail together: the correlation of their correctness is \gRho, against \hRho for two people. Once GPT-4o has answered a question wrongly, another call is right only \gNextOne\% of the time, while a random person is right \gPersonOne\% of the time. After three failed calls the figures are \gNextThree\% and \gPersonThree\%. Much of the first gap comes from moral-scenario questions in which both scenarios are wrong, a verdict that GPT-4o's free-text answers almost never give. In mathematics, where the crowd workers are weak, one more call and a person are about equally likely to be right after a single failure (\mathGNextOne\% and \mathGPersonOne\%). After three failures another call is right \mathGNextThree\% of the time and a person still \mathGPersonThree\%. The widening comes from the retry's collapse, which even a random guess would exploit; what decides the comparison is how people do on the questions the model keeps failing. The first failure is news about the question: outside moral scenarios people are right \cdNmPersonZero\% of the time on fresh questions and \cdNmPersonOne\% on the questions GPT-4o has failed once. Further failures are news about the model. Outside moral scenarios, a question that is harder for GPT-4o is also harder for people on fresh questions (slope \cdNmSlopeZero), but not among the questions GPT-4o has failed (slope \cdNmSlopeOne). With moral scenarios included the relation reverses: GPT-4o's most persistent failures are on questions people find easier, a pattern that no common scale of difficulty can produce. For Llama-3.1-8B, a weaker model, every failure still marks a question people find harder. A person also beats another call after failures of Llama-3.1-8B and of each of six open models, and letting a model reason before it answers does not change the ordering.

The answer to the second question is a ledger. A second source's chance of being right after a failure is its accuracy minus an overlap penalty, its covariance with the failed answer scaled by the failure rate. On GPT-4o's failures, another call under the same protocol has the highest accuracy and the largest penalty of ChatBench's sources; a person has a lower accuracy and the smallest penalty. Machine sources can match or beat the person when they avoid the failed answer's errors. GPT-4o asked for a letter after five solved examples is competitive with a person as a check on its own free-text failures, and GPT-4o is a better check on Llama-3.1-8B than a person is. Variations that keep the failed answer process, another persona or a higher temperature for the retry, buy little. Among people, shared information works the same way. In the wisdom-of-crowds game, some players had seen the same earlier answers as a player who failed. They were less likely to be right, and more likely to repeat the same wrong answer, than players who had seen different ones.

What a designer should do depends on what the system learns about a failure. When a test certifies failure, retries are cheap extra chances before a person, but a different second attempt is worth more than a repeated one. Switching GPT-4o's second attempt to the protocol with examples raised final accuracy by \swFinal points and cut referrals to people by \swReferAbs points at the same number of attempts. The people who received the remaining questions were right \swPersonRefAbs points less often, because the better second attempt removed questions they would have solved. The best last answer and the best attempt before a person are therefore different things: before a person, an attempt is worth what it solves that the person would miss. When correctness is hidden, overlap shows up as weak corroboration. A retry flags \soCbRetryFlagWrong\% of an open model's wrong answers on ChatBench and a person \soCbPersonFlagWrong\%, and an answer that a retry agrees with is wrong almost as often as an unchecked one.

Finally, people who consulted the same AI before answering became tied to it. Their chance of being right rose with the model's (correlation \asCorrAssisted, against \asCorrAlone without the AI), in line with the warning of \citet{fugener2021borgs} that people working with AI lose the knowledge that makes them distinct. On the questions where the model fails, their accuracy did not differ clearly from that of people who never saw it, so the data show alignment but not a loss of recovery.

The paper makes three contributions. First, it extends human-AI complementarity from a fixed set of tasks to the sequence of failures a system observes. Research on complementarity shows why a less accurate person can improve a human-AI system \citep{fugener2021borgs,fugener2026roles,hemmer2025complementarity}; we show how that comparative advantage changes as failures accumulate. Repeated failures of a fixed protocol concentrate the work on questions it seldom solves. Whether a person overtakes another call depends on how people do on those questions, not on their standing after one failure. Two sources that look equally useful after one failure can diverge after several, so a measure of complementarity taken on a fixed set of tasks does not settle which source to ask. We also give a test of what a failure reveals, which holds however the two sources respond to difficulty. On a common scale of difficulty, people's success keeps falling with the model's among the questions that remain. For GPT-4o it does not. Its first failure marks a harder question, and its further failures mark the model. Second, it gives a tool for choosing the next source: the value of a check after a failure is a ledger of accuracy and overlap. The ledger ranks people, other prompts and other models on the same failures and splits the double-fault measure of ensemble diversity \citep{kuncheva2003measures} into its two parts. It also qualifies the single-quality view of decision layers \citep{zhong2026integration}: the most accurate source, the same AI again, was the weakest check on its own failures. Third, it distinguishes the value of a final answer from the value of a machine attempt before human review. The latter changes the work that reaches people: an upstream change can save human effort while adding little accuracy, and it can raise or lower reviewers' measured accuracy without any change in their skill.

\section{Theory and Hypotheses}
\label{sec:theory}

\subsection{Complementarity when an AI answer has failed}

Information systems research describes the move from tools that people use to agentic artifacts to which people delegate tasks \citep{baird2021delegation}. The management literature frames the choice as automation, which removes the person, against augmentation, which keeps the person and the machine working together \citep{raisch2021automation}. The question that runs through this work is when people add value to an AI, and the answer it has converged on is complementarity. Human and machine judgments complement each other when their errors differ, and the gain from combining them is limited by how strongly their errors are correlated \citep{steyvers2022complementarity}. \citet{hemmer2025complementarity} separate the complementarity potential of a human-AI pair from the performance a team actually realizes and trace the potential to information and capability asymmetries between the two. \citet{fugener2021borgs} call what humans know that an AI does not ``unique human knowledge'' and show that AI advice erodes it: people who received AI advice became more accurate individually but converged on the same answers. \citet{fugener2026roles} distinguish complementarity between tasks, where people and AI are good at different tasks, from complementarity within a task, and find that AI should automate the relatively easy tasks, augment people where the two perform alike, and leave the hardest tasks to people. Related work asks when people delegate tasks to the AI and how system information helps them do so \citep{fugener2022cognitive,taudien2026enhancing}, and how people use AI advice more generally \citep{bansal2021whole,jussupow2021augmenting}. \citet{kong2026correlation} use the ChatBench data that we also use to model how workers combine their own evidence with AI advice. Evidence that people recover what AI misses is accumulating. Hybrid collectives of physicians and language models diagnose clinical vignettes better than either alone, because the two make different kinds of errors \citep{zoller2025collectives}. Loan evaluators corrected machine errors when information prompted them to rethink \citep{lu2025information}, and AI assistance helps on some tasks and hurts on others of seemingly similar difficulty \citep{dellacqua2026jagged}. In these studies, the comparative advantage of people and AI is a property of tasks, measured over a fixed set of them.

Large language models changed the cost of the alternative to a human check. Another answer from a model costs a fraction of a cent and a few seconds, so systems now check machine output with more machine output. Self-consistency keeps the most frequent of several sampled answers \citep{wang2023selfconsistency}; compound systems vote across many calls \citep{chen2024morecalls,li2024moreagents}; agents debate \citep{du2024debate}; and repeated sampling with a verifier raises the share of problems solved \citep{brown2024monkeys}. Aggregating several outputs of the single best model can even beat mixing outputs of different models, because mixing lowers average quality \citep{li2025selfmoa}. Information systems research has taken up these designs: \citet{yahav2026aqer} evaluate free-text answers from language models and crowd workers by aggregating several responses to the same question into a synthetic correct answer. \citet{zhong2026integration} models decisions that pass through several layers, human or machine, each of which can correct earlier errors and introduce new ones; in that model, higher-quality layers belong later, and generative AI is more likely to be the final decision maker. Computer science has begun to document the limits of these designs. Gains from voting can reverse on hard questions \citep{chen2024morecalls}, and debate adds little beyond the vote it contains \citep{choi2025debate}. Imperfect verifiers cap what resampling can reach \citep{stroebl2024limits}, errors repeated across samples are hard to detect \citep{tan2025consistent}. Different models also share errors \citep{kim2025correlated,goel2025alike}, and panels of model reviewers have scoring errors two to four times as correlated as human reviewers' \citep{wei2026echoes}. What neither literature describes is how comparative advantage changes as a system learns that its AI has failed. Each failure changes which questions remain, and with them which source should answer next: another call, a different way of asking the same model, another model, or a person.

\subsection{Two forces after a failure}

A failure tells a system something about the question: it is one on which the failed source tends to be wrong. Whether that makes a person or another call the better next source depends on two forces that pull in opposite directions.

\paragraph{Common difficulty.} Some questions are hard for any solver, as some test items are hard for most respondents. If the questions that defeat a model are of this kind, its failures select questions on which people fail too. The person's chance of being right then falls with every failure, because the questions that remain are harder for people as well, and the person's lead over another call need not grow. Errors shared across models \citep{kim2025correlated,goel2025alike} and between people and AI \citep{steyvers2022complementarity} point to this force, and designs that favor aggregated output from the strongest model \citep{li2025selfmoa} or place the highest-quality source last \citep{zhong2026integration} presume it.

\paragraph{Protocol-specific difficulty.} Other questions are hard for one source because of how it was built or asked. We call a model together with the way it is asked (the prompt, the answer format and the decoding settings) a protocol. Each call under one protocol samples from the same answer distribution, so if a model fails because of its training or its prompt, its failures select questions that are hard for that protocol but not for sources built or asked differently. The idea has a long lineage. Independently written versions of a program tend to fail together, because the inputs on which programmers make mistakes are shared \citep{eckhardt1985coincident}. Versions built with deliberately different methods are less likely to fail together, and can in principle fail together less often than independent versions would \citep{littlewood1989coincident}. Two answers from the same mind are worth far less than two answers from two people \citep{vul2008crowd,herzog2009wisdom}, a source that repeats another's errors adds little \citep{clemen1985limits}, and people hold knowledge that a given AI lacks \citep{fugener2021borgs}. If this force dominates, the person's chance holds up as failures accumulate, and the person's lead over another call widens with every failure. A less accurate person overtakes a more accurate model if people solve some of the questions the model never solves (Proposition~\ref{prop:k}). Other protocols or models that do not share the failed protocol's errors hold up as well.

Both forces operate in any real task, and the balance can differ between the questions a model fails once and the questions it keeps failing. Section~\ref{sec:model} gives a measure of the balance at each depth: the slope of people's success on the model's among the questions that remain. Common difficulty keeps that slope from turning negative however the two sources respond to difficulty, so a negative slope among the remaining questions rejects it, and a slope of zero where both sources' success still varies is evidence against it. The relation on fresh questions, which reflects the between-task complementarity of \citet{fugener2026roles}, also projects forward: if it held unchanged on the questions a model keeps failing, it would forecast the person's success after any number of failures. Either result would be informative. If people's success kept falling with the model's, repeated failures would identify questions that need expertise both sources lack, a limit to the case for escalating to people; if it stopped falling, repeated failures would say more about the model than about the question. Table~\ref{tab:views} sets out what each force predicts.

\begin{table}[t]
\centering
\caption{What the two forces predict as an AI model's failures accumulate.}
\label{tab:views}
\small
\begin{tabular}{p{4.2cm}p{5.2cm}p{5.2cm}}
\toprule
Observable & Common difficulty dominates & Protocol-specific difficulty dominates \\
\midrule
A person's chance of being right on the remaining questions & Falls with every failure: the questions that are harder for the model are harder for people (positive slope) & Stops falling, or rises: the slope is zero or negative among the remaining questions, while people's success there still varies \\
A person's lead over another call & May stop growing; a less accurate person need not overtake & Grows with every failure; a less accurate person overtakes if people solve some of the questions the model never solves \\
Another protocol or model & Loses accuracy on the failed questions as a person does & Does better than another call to the extent that it does not share the failed protocol's errors \\
A person who saw the same information as a person who failed & As likely to be right as one who saw other information & Less likely to be right; more likely to repeat the same wrong answer \\
\midrule
\multicolumn{3}{p{14.9cm}}{\emph{Outcome that would not separate them:} another call's success collapses and the person's lead grows. A random guess also gains on a collapsing retry, so widening alone is not evidence for either force.} \\
\bottomrule
\end{tabular}
\end{table}

\subsection{A model of the second answer}
\label{sec:model}

Let a question $x$ be drawn from a population of questions. A call to the model is correct with probability $p(x)$, and calls are independent given $x$. A randomly drawn person is correct with probability $h(x)$, independently of other people and of the model's calls given $x$. Write $X=\mathbb{E}[p]$ and $H=\mathbb{E}[h]$ for the two sources' accuracy on a first answer, with $0<X<1$, and
\begin{equation}
\rho=\frac{\mathrm{Var}(p)}{X(1-X)}
\label{eq:rho}
\end{equation}
for the correlation between the correctness of two calls on a randomly drawn question. When $\rho=1$ every question is answered either always correctly or never; when $\rho=0$ every question is equally hard for the model, and its calls behave like independent coin flips. Calls are independent given the question, so $\rho$ measures how much the model's difficulty varies across questions, which is what makes its errors repeat. The same definition gives $\rho_H$ for two people. It differs from the correlation across questions between the model's and the people's success rates, $\mathrm{corr}(p,h)$, which we also report.

\begin{proposition}[Value of a second answer after a failure]
\label{prop:one}
Let $q(x)$ be the probability that a second source is right on question $x$, independent of the model's first call given $x$, with accuracy $Q=\mathbb{E}[q]$. After one failed call, the second source is right with probability
\begin{equation}
\Pr(\text{second right}\mid\text{first call wrong}) = Q-\frac{\mathrm{Cov}(p,q)}{1-X}.
\label{eq:after}
\end{equation}
For another call to the same model ($q=p$) this equals $X(1-\rho)$. For a person ($q=h$) it equals $H-\mathrm{Cov}(p,h)/(1-X)$.
\end{proposition}

Equation~\eqref{eq:after} separates a source's accuracy, $Q$, from a second term, which we call the overlap penalty, $\mathrm{Pen}_q=\mathrm{Cov}(p,q)/(1-X)$: the accuracy a source loses on the failed source's failures, in proportion to how much its success moves with the failed source's. Every second source has a ledger, accuracy minus overlap penalty. The penalty is negative when a source does better on the failed source's failures than on average. Another call has penalty $\mathrm{Var}(p)/(1-X)$, and among sources whose success varies across questions no more than the model's ($\mathrm{Var}(q)\le\mathrm{Var}(p)$), none has a larger one, since $\mathrm{Cov}(p,q)\le\sqrt{\mathrm{Var}(p)\mathrm{Var}(q)}\le\mathrm{Var}(p)$. A person beats another call after one failure exactly when
\begin{equation}
D_1 = (H-X)+\left(\mathrm{Pen}_p-\mathrm{Pen}_h\right) = (H-X)+\frac{\mathrm{Var}(p)-\mathrm{Cov}(p,h)}{1-X} > 0 .
\label{eq:cross}
\end{equation}
The first term is the difference in accuracy, negative for a less accurate person, and the second the difference in overlap penalties. A model that is right $90\%$ of the time with $\rho=0.8$ has $X(1-\rho)=18\%$ after a failure, so it is beaten by any source whose accuracy minus overlap penalty exceeds $18\%$. The same comparison ranks any two second sources. For a fixed failed source $A$, the ranking is equivalent to ranking second sources $B$ by the double-fault measure of ensemble diversity, the share of cases that both get wrong \citep{kuncheva2003measures}, since $\Pr(B\text{ right}\mid A\text{ wrong})=1-\mathrm{DF}_{AB}/\Pr(A\text{ wrong})$ with or without independence. What Equation~\eqref{eq:after} adds is the split of that quantity into the second source's own accuracy and its overlap with the failed source. Under independence given the question, it also gives a way to compute the quantity for sources observed separately, such as people and models that never answered the same question together. Multiplied by the failure rate $1-X$, the same quantity for a person is the share of cases in which the AI is wrong and the person right. When the AI is the more accurate of the two, this is the inherent complementarity potential of the pair in the framework of \citet{hemmer2025complementarity}: what the pair would gain if every failed answer that the person gets right went to the person. Equation~\eqref{eq:after} therefore states complementarity conditional on the AI's failures, as a ledger of the person's accuracy and the person's overlap with the AI.

\begin{proposition}[Repeated failures]
\label{prop:k}
After $k\ge 0$ failed calls, another call is right with probability $G_M(k)=\mathbb{E}_k[p]$, and a person with probability $G_H(k)=\mathbb{E}_k[h]$, where $\mathbb{E}_k$, and likewise $\mathrm{Var}_k$ and $\mathrm{Cov}_k$, weight questions in proportion to $(1-p)^k$. Then
\begin{equation}
G_M(k)-G_M(k+1)=\frac{\mathrm{Var}_k(p)}{\mathbb{E}_k[1-p]}\ge 0,\qquad G_H(k+1)-G_H(k)=-\frac{\mathrm{Cov}_k(p,h)}{\mathbb{E}_k[1-p]}.
\end{equation}
Each failure lowers the value of another call by the remaining spread of the model's difficulty, while it moves the value of a person only through the covariance between the two. The person's lead $D_k=G_H(k)-G_M(k)$ therefore changes by
\begin{equation}
D_{k+1}-D_k=\frac{\mathrm{Var}_k(p)-\mathrm{Cov}_k(p,h)}{\mathbb{E}_k[1-p]},
\label{eq:widen}
\end{equation}
and widens at a failure exactly when the remaining spread of the model's difficulty exceeds its remaining covariance with the person's. If the model never solves a positive share of questions, $G_M(k)\to 0$ and $G_H(k)\to\mathbb{E}[h\mid p=0]$.
\end{proposition}

Proofs are in Appendix~\ref{app:proofs}. The first half of Proposition~\ref{prop:k} is an instance of survivor selection: whenever success probabilities differ across the questions that remain, those that survive a further failure have lower success probabilities, so the next call's chance falls even though each call is a fresh draw. It follows from the setup and is not a hypothesis. What the setup leaves open is the person's path. Write $b_k=\mathrm{Cov}_k(p,h)/\mathrm{Var}_k(p)$ for the slope of people's success on the model's among the questions that remain after $k$ failures, defined when $\mathrm{Var}_k(p)>0$. Equation~\eqref{eq:widen} becomes
\begin{equation}
D_{k+1}-D_k=(1-b_k)\,\frac{\mathrm{Var}_k(p)}{\mathbb{E}_k[1-p]},
\label{eq:slope}
\end{equation}
so the person's lead widens when people's success tracks the model's less than one for one on the remaining questions, and a wider lead need not make the person the better source. The slope measures the balance of the two forces among the remaining questions: it is near one when the questions that are hard for the model are as hard for people, and near zero when they are hard for the model alone. Its sign gives a test that does not depend on how either source responds to difficulty.

\begin{corollary}[Common difficulty keeps the slope from turning negative]
\label{cor:sign}
Suppose difficulty is common to the two sources: there is an index $d(x)$ such that $p(x)$ and $h(x)$ are both non-increasing functions of $d(x)$. Then $\mathrm{Cov}_k(p,h)\ge 0$ for every $k$, so $b_k\ge 0$ and no failure raises a person's chance of being right. The covariance is zero only if no two of the remaining questions differ in both the model's and people's chance of success.
\end{corollary}

A negative slope among the remaining questions therefore rejects common difficulty, whatever the shape of the two response functions: the questions the model fails most persistently are then the ones people find easier. A slope of zero while people's success still varies across the remaining questions says that the questions that are harder for the model are, on average, no harder for people. A positive slope is what common difficulty predicts, although difficulty that a protocol shares with people for other reasons would also produce one, so the test can reject common difficulty but cannot show that it holds. If the relation on fresh questions were linear, $\mathbb{E}[h\mid p]=a+bp$, it would hold on every set of remaining questions, because the failure weights depend on $p$ alone, so that
\begin{equation}
G_H(k)=a+b\,G_M(k)\quad\text{for every }k,
\label{eq:forecast}
\end{equation}
and with $b<1$ a person who starts behind overtakes another call once $G_M(k)<a/(1-b)$, which requires $a>0$. Equation~\eqref{eq:forecast} turns the fresh-question relation into a forecast of the person's path, which holds when the slope keeps its fresh-question value at every depth. The person's departure from the forecast after $k$ failures equals $\sum_{j<k}(b_0-b_j)\{G_M(j)-G_M(j+1)\}$, so a person above the forecast shows that the slope has been below its fresh-question value at earlier depths, and the departure accumulates those differences in points of accuracy. A relation that flattens where the model's success is low lowers the slope even on a common scale of difficulty, so the forecast measures how far the person's path departs from the average relation, and the sign of $b_k$ tests common difficulty. When $a$ and $b$ are fitted by least squares on fresh questions, the forecast holds after one failure by construction, because least-squares residuals have mean zero and are uncorrelated with $p$, so the comparison begins with the second failure. Two sources with the same accuracy, the same overlap with the model and the same standing after one failure can still part after several. This happens when one is strong on the questions the model rarely solves and the other on questions the model solves half the time. In the example of Appendix~\ref{app:proofs}, two pools of people are each right 45\% of the time on fresh questions and 37\% after one failure, against 38\% for another call. After three failures one pool is right 34\% of the time and the other 24\%, against 27\% for another call. The standing after one failure therefore does not settle which source a system should use after several, and a single measure of complementarity on a fixed set of tasks does not settle it either.

For numeric estimates the same logic appears when an answer's error is split into a shared part and a varying part. Write an answer as $y=\theta+\beta(x)+\varepsilon$, where $\theta$ is the true answer, $\beta(x)$ is the error that every answer from the source shares on question $x$ (bias) and $\varepsilon$ is the part that varies from answer to answer (noise), with variance $\sigma^2(x)$. The average of $n$ independent answers has expected squared error $\mathbb{E}[\beta^2]+\mathbb{E}[\sigma^2]/n$, so averaging removes only noise (Appendix~\ref{app:proofs}). A crowd of people gains from size when most of a person's error is noise; repeated calls gain little when most of a model's error is shared.

\subsection{Mechanism and hypotheses}

The mechanism operates at the level of the system, not of the person. The people in our data never see an AI failure; they answer the original question. What a designer controls is which source receives the questions that remain after a failure, and what that source shares with the failed one. Failures select questions (Proposition~\ref{prop:k}). The selected questions are hard for the failed protocol, and the two forces decide whether they are also hard for the next source. A source with the same protocol shares the difficulty fully; a protocol that adds information, such as solved examples, or a model trained elsewhere shares part of it; and a person shares it to the extent that people find the same questions hard. The ranking of next sources follows from Equation~\eqref{eq:after} at each depth, and the work left to people follows from which questions the earlier sources resolve. Shared information enters through the same channel: a checker who saw what the failed source saw shares more of its difficulty. The mechanism has boundaries that can be measured before outcomes are compared. Where a model's success probability on a question is intermediate, its errors are partly slips that a retry corrects. Where a machine source is more accurate than the failed one on fresh questions and less correlated with it, it can beat a person. A person who shares the failed source's information loses part of the advantage. Four hypotheses follow.

\begin{hypothesis}[Persistent errors]
\label{h:persist}
The correctness of repeated calls under one protocol is more strongly correlated across calls than the correctness of different people's answers to the same question, and a larger share of a model's numeric error is shared across its answers.
\end{hypothesis}

\begin{hypothesis}[Ask someone else]
\label{h:ask}
As a model's failures accumulate on the same bank of questions, two predictions compete. \emph{H2-A (common difficulty):} among the questions that remain after each failure, people's success keeps falling with the model's ($b_k>0$), so every failure lowers a person's chance of being right. \emph{H2-B (protocol-specific difficulty):} among the remaining questions the relation vanishes or reverses ($b_k\le 0$) while people's success still varies, so further failures leave a person's chance in place or raise it. The person's lead over another call under the same protocol then grows with every failure, and a person overtakes a model that is more accurate on fresh questions if people solve some of the questions the model never solves.
\end{hypothesis}

\begin{hypothesis}[Shared information]
\label{h:shared}
A person who saw the same displayed information as a person who failed is less likely to be right, and more likely to repeat the same wrong option, than a person who saw different information.
\end{hypothesis}

\begin{hypothesis}[Consulting the same AI]
\label{h:borg}
People who consult the model before answering become more aligned with it: their success rises with the model's success across questions.
\end{hypothesis}

Hypothesis~\ref{h:shared} separates shared information from a simpler story in which people are just better at some kinds of questions: if the latter held, the information two people had seen would not matter. Hypothesis~\ref{h:borg} concerns alignment; whether consulting the AI also lowers people's success on its failures depends, by Equation~\eqref{eq:after}, on whether their overlap with the model rises by more than their accuracy, a separate question. The comparisons among machine sources, and the consequences for workflows with and without a test that certifies failure, are reported as measurements of the mechanism.

\section{Data and Measures}
\label{sec:data}

The tests need questions with a known answer that were answered by many people and many times by AI. Two public data sets meet this need, and open models run on the same questions extend the AI side.

\subsection{Study 1: ChatBench}

ChatBench \citep{chang2025chatbench} was built to compare what people and language models achieve alone and together. It covers \cbNq multiple-choice questions with four options each, drawn from five MMLU subjects: elementary, high school and college mathematics, conceptual physics, and moral scenarios. Participants were recruited on Prolific in the United States, received a base payment and a bonus of \$0.10 for each correct answer, and answered thirteen questions each. We use the analysis sample that the authors of ChatBench released for their preregistered full study; the analyses in this paper are secondary and were not part of that preregistration. In the first phase, participants answered questions alone. In the second phase, they answered further questions with a chatbot backed by GPT-4o or Llama-3.1-8B: in the answer-first condition they first answered alone and then with the chatbot, and in the direct-to-AI condition they went to the chatbot at once. In all, \cbNpeople people gave \cbNans answers without any AI help, \cbNphaseOne in the first phase and \cbNphaseTwo in the second phase before opening the chatbot, a median of \cbNmedian per question (minimum \cbNmin). Every person answered each question at most once.

The release also contains the models' own answers, generated at temperature 0.7, the setting of the chatbot in the user study, under three protocols. In the free-text protocol the model receives the question and options with no instructions and writes a response, from which a separate GPT-4o call extracts the chosen option. In the two letter-only protocols the model is told to answer with a single letter, either directly or after five solved examples from the same subject. For each question, model and protocol, the release records how many of up to \cbRuns answers are correct, though not which wrong option was chosen. Of the \cbNq GPT-4o free-text sets, \cbNcomplete are complete and \cbNshort are shorter, because the extraction step occasionally failed and, for one moral-scenario question, the model deployment's content filter blocked most responses. Our main AI source is the free-text protocol, the one closest to how people use a chatbot.

\subsection{Study 2: the wisdom-of-crowds game}

\citet{simoiu2019wisdom} ran a game on Amazon Mechanical Turk in which about \simNplayersAll players answered questions from fifty domains. Players were paid per completed domain, with a bonus that depended on their rank, worked against a timer, and were told not to use outside materials. Each player was randomly assigned to one of four conditions. In the control condition players saw no one else's answers. In the three social conditions they saw information about earlier answers before giving their own: the three most frequent answers (consensus; for numeric questions, the median of earlier answers), the three most recent answers, or the answers of the three most confident earlier players. The first players on each question saw no cue, and the cue changed as answers arrived.

We keep the nine domains that are pure text knowledge questions and drop domains with an image, audio or video cue, which the open models cannot read, and the three forecasting domains, whose 2017 events are now known to any model. Five domains are multiple choice (word analogies, synonyms, idioms, the U.S.\ brand with the most sales in a product category, and the date of a holiday in 2017), with four to six options. We drop \simNdropped questions whose released answer key is not among the options, which leaves \simNqMC questions. We keep the other keys as released; one key in the idioms domain is doubtful, so we also report the main comparison without that domain. Four domains ask for a number (a celebrity's age in 2017, the driving distance between two U.S.\ cities, a country's GDP per capita, and the year of a U.S.\ historical event), \simNqNum questions in all. The control condition has a median of \simNmedianControl answers per question from \simNpeopleControl players, and each social condition has a similar number. In the social conditions we use the answers given after a cue was shown.

\subsection{Open models}

Stored answers from two models cannot show what makes a second answer differ from the first. We therefore ran six open models from six developers on every multiple-choice question of both studies: Llama-3.1-8B-Instruct (Meta), Qwen2.5-7B-Instruct (Alibaba), Mistral-7B-Instruct-v0.3 (Mistral AI), Phi-4-mini-instruct (Microsoft), OLMo-2-7B-Instruct (Allen Institute for AI) and Gemma-2-9B-it (Google), each in a four-bit build run on a laptop. For multiple-choice questions we do not need to sample. One forward pass gives the probability of each option letter as the model's next token after the prefix ``Answer:'', so we obtain each model's answer distribution over the option letters exactly, given the prompt and the four-bit build, at any temperature. The option letters carry \lmLetterMass of the next-token probability on average, and we renormalize over them. Each question is posed in nine versions: the original wording, three rotations of the order of the options, and five personas (for example, ``You are a 67-year-old retired accountant''). For the numeric questions we sample answers: \nmBase answers per question at temperature 0.7, \nmBase at temperature 1.0, and \nmPersona from each persona. To check whether persistence comes from answering with a bare letter, we also let Llama-3.1-8B and Qwen2.5-7B reason briefly before answering: each is asked to think the question through and end with its answer letter. We sample \rzSamples answers per question at temperature 0.7, with at most \rzMaxTokens new tokens, on a random \rzLCbNq of the ChatBench questions and all \rzLCrNq multiple-choice questions of the game. An answer cut off before it states a letter counts as a failure.

\subsection{Measures}

For each source and question we record the share of answers that are correct. The person-level quantities are averages over people drawn at random from the question's respondents; the model-level quantities are averages over calls. The main measures follow Section~\ref{sec:theory}. Appendix~\ref{app:estimators} gives the estimators.

\paragraph{Accuracy and error persistence.} Accuracy is the mean of $p(x)$ or $h(x)$ over questions. Error persistence is $\rho$ in Equation~\eqref{eq:rho}, the correlation between the correctness of two answers from the same source to the same question. We also report how often two wrong answers pick the same wrong option.

\paragraph{Ask again or ask someone else.} After $k$ failed calls, the chance that another call is right is $G_M(k)$ and the chance that a random person is right is $G_H(k)$ (Proposition~\ref{prop:k}). With $n$ stored calls on a question, $m$ of them correct, the term $(1-p)^k$ is estimated without bias by $\binom{n-m}{k}/\binom{n}{k}$, and $(1-p)^k p$ by the difference between the estimates for $k$ and $k+1$. Because people and calls are independent given the question, the person's term is the product of this weight and the question's share of correct people. For the open models these terms are exact. Two benchmarks put the person's path in context. A uniform random guess is right with probability one over the number of options at every depth. The forecast of Equation~\eqref{eq:forecast} applies a least-squares line of the people's share right on the model's share right, fitted across fresh questions, to the questions that remain after $k$ failures. For stored calls the slope divides by an estimate of $\mathrm{Var}(p)$ that removes the sampling noise in the stored shares, so that noise does not flatten the line and the forecast equals the observed person exactly after one failure. The slope $b_k$ of people's success on the model's among the questions that remain after $k$ failures, whose sign Corollary~\ref{cor:sign} ties to the two forces, is estimated from the same weights with the noise in both sources' shares removed. To see how much of a model's failure pattern other solvers share, we also predict each question's success rate for GPT-4o and for people from how hard the six open models find the question.

\paragraph{Which second source.} The same weights give the chance that any other source is right after $k$ failures of a first protocol: the share right of a different ChatBench protocol, of another open model, of another prompt to the same open model, or of the people, averaged over questions with weights $\binom{n-m}{k}/\binom{n}{k}$. Every comparison therefore holds the failed questions fixed. Following Equation~\eqref{eq:after}, we split each source's chance after one failure into its accuracy and its overlap penalty. Because the weights concentrate on fewer questions as failures accumulate, we report the effective number of questions behind each estimate.

\paragraph{Second opinions without a verifier.} When correctness is hidden, a second answer is useful if it disagrees with wrong first answers and agrees with right ones. For the open models, whose full answer distributions we know, we measure how often a second source flags a wrong first answer (gives a different answer), how often it flags a right one, and how often an answer on which the two agree is wrong.

\paragraph{Escalation policies.} When a test certifies failure, we evaluate complete policies on the same questions: a sequence of machine attempts, each accepted if right, followed by one person who has not seen the earlier answers. For each policy we compute the expected number of attempts, the share of questions referred to a person, the final accuracy and the person's accuracy on the referred questions, from the same unbiased failure weights. When correctness is hidden, we compare rules that send a fixed share of questions to a person.

\paragraph{Crowds and repetition.} We compare the plurality answer of $n$ people with the plurality of $n$ calls, and the share of questions on which at least one of $n$ answers is correct, the quantity that matters when a reviewer can recognize the right answer.

\paragraph{Numeric error.} For numeric questions we measure each answer's error on a log scale for distances and GDP and in raw units for ages and years. We divide it by the spread of the control players' answers to the same question (1.4826 times the median absolute deviation), so that errors are comparable across questions. Standardized errors are capped at $\pm 6$ for every source alike. For each source and question we split the mean squared error into the squared mean error (bias) and the variance across answers (noise).

\paragraph{Inference.} All confidence intervals resample questions with replacement (\nBoot draws unless stated otherwise) and report the 2.5th and 97.5th percentiles; differences between sources are resampled in pairs, on the same questions. Questions are the unit of resampling because every comparison is made within questions. The intervals describe variation across questions given the observed answers and the fixed set of models.

\section{Results}
\label{sec:results}

\subsection{Errors that repeat}

Table~\ref{tab:persist} reports accuracy and error persistence for every source. In ChatBench, a person answering alone is right \hX\% of the time, and two people's answers to the same question are only weakly linked: the correlation of their correctness is \hRho (95\% interval \hRhoLo--\hRhoHi). GPT-4o's free-text answers are far more accurate, at \gX\%, and far more persistent, with a correlation of \gRho (\gRhoLo--\gRhoHi) between two calls. On \gAlwaysRight\% of the questions all of its stored calls are right, and on \gAlwaysWrong\% all are wrong. When GPT-4o answers with a letter only, without writing out its reasoning, persistence rises to \gLoRho. Llama-3.1-8B is less accurate and less persistent (\lX\% and \lRho), but its calls are still three times as correlated as people's.

The six open models show the same contrast on both question sets. On the ChatBench questions their correlation between two calls at temperature 0.7 averages \lmCbRho (range \lmCbRhoMin--\lmCbRhoMax), and on the wisdom-of-crowds questions \lmCrRho, against \hRho and \simRhoControl for people. When two answers are both wrong, two calls of an open model pick the same wrong option \lmCbSameWrong\% of the time on ChatBench, while two people do so \cbSameWrong\% of the time; in the wisdom-of-crowds questions the figures are \lmCrSameWrong\% and \simSameWrongControl\%. A model's wrong answer is usually the same wrong answer. Accuracy does not buy independence: on both question sets the two most accurate open models, Qwen2.5-7B and Gemma-2-9B, also have the two highest correlations between calls (Table~\ref{tab:open}), just as GPT-4o is both more accurate and more persistent than Llama-3.1-8B.

The numeric questions give the same picture in units of error. Of a typical player's squared error, \simNoiseSharePeople\% is noise, the part that differs from player to player; of an open model's, only \simNoiseShareModels\% (range \simNoiseShareModelsMin--\simNoiseShareModelsMax) is noise, and the rest is error that every call repeats. With a looser cap on standardized errors ($\pm 20$ instead of $\pm 6$) the shares are \simNoiseSharePeopleWide\% and \simNoiseShareModelsWide\%. Hypothesis~\ref{h:persist} is supported in every source and format.

\begin{table}[t]
\centering
\caption{Accuracy and error persistence by source. Accuracy: share of first answers that are right. $\rho$: correlation between the correctness of two answers from the same source to the same question (Equation~\eqref{eq:rho}). Right after a failure: chance that a second answer from the same source is right when the first was wrong, $X(1-\rho)$. Same wrong option: chance that two wrong answers pick the same option (not available for the stored ChatBench calls, which record only correctness). Open models at temperature 0.7.}
\label{tab:persist}
\small
\begin{tabular}{lrrrr}
\toprule
Source & Accuracy (\%) & $\rho$ & Right after a failure (\%) & Same wrong option (\%) \\
\midrule
\multicolumn{5}{l}{\emph{Study 1: ChatBench, 396 questions}}\\
People answering alone & 58.7 & 0.18 & 48.1 & 41.8 \\
GPT-4o, free text & 87.0 & 0.76 & 20.8 & -- \\
GPT-4o, letter only & 68.4 & 0.87 & 9.2 & -- \\
GPT-4o, letter only with five examples & 71.0 & 0.84 & 11.3 & -- \\
Llama-3.1-8B, free text & 63.9 & 0.55 & 28.5 & -- \\
Llama-3.1-8B, letter only & 41.5 & 0.44 & 23.3 & -- \\
Llama-3.1-8B, letter only with five examples & 39.2 & 0.39 & 23.9 & -- \\
Six open models, mean & 44.3 & 0.74 & 11.2 & 82.0 \\
\midrule
\multicolumn{5}{l}{\emph{Study 2: wisdom-of-crowds game, 98 multiple-choice questions}}\\
People, no cue & 60.8 & 0.23 & 46.6 & 45.9 \\
People shown the consensus & 71.8 & 0.57 & 30.7 & 80.8 \\
People shown the most recent answers & 72.3 & 0.44 & 40.4 & 67.3 \\
People shown the most confident answers & 70.6 & 0.63 & 26.0 & 82.4 \\
Six open models, mean & 67.9 & 0.83 & 11.4 & 84.8 \\
\bottomrule
\end{tabular}
\end{table}

\subsection{Ask again or ask someone else}

\begin{figure}[t]
\centering
\includegraphics[width=\linewidth]{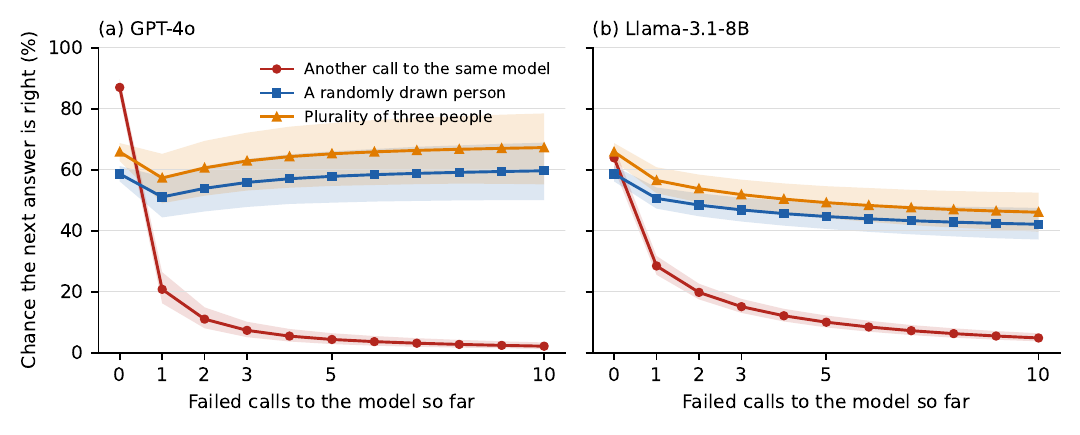}
\caption{Ask again or ask someone else (ChatBench, free-text answers). Each line is the chance that the next answer is right, given that the model's first $k$ calls on the question were wrong. Red circles: another call to the same model. Blue squares: one randomly drawn person who answered alone. Orange triangles: the plurality answer of three randomly drawn people. Shaded bands are 95\% intervals from \nBoot bootstrap resamples of questions. The estimates rest on fewer questions as failures accumulate: for GPT-4o the effective number of questions is \fbNeffOne after one failure and \fbNeffThree after three.}
\label{fig:askagain}
\end{figure}

Figure~\ref{fig:askagain} traces the chance that the next answer is right after $k$ failed calls. For GPT-4o, the first call is right \gX\% of the time. After one failure, another call is right \gNextOne\% of the time and a randomly drawn person \gPersonOne\%, a gap of \gGapOne points (95\% interval \gGapOneLo--\gGapOneHi). After three failures another call is right \gNextThree\% of the time and a person \gPersonThree\%; after ten failures, \gNextTen\% and \gPersonTen\%. Each failure removes questions on which the model's success probability is high and leaves those on which it is low. The person's chance moves little: across questions, people's share right has little to do with the model's (correlation \gCorrPH). Within the same bank of questions, where each depth of failure defines a new mix, the person's lead grows by \fbGrowth points from the first to the third failure (\fbGrowthLo--\fbGrowthHi). For Llama-3.1-8B the pattern is the same, starting from a lower accuracy: \lNextOne\% against \lPersonOne\% after one failure and \lNextThree\% against \lPersonThree\% after three.

The pooled figures combine subjects in which the model's failures differ in kind. On the \moralNq moral-scenario questions people are as accurate as GPT-4o (\moralHuman\% and \moralG\%), and GPT-4o's free-text failures are almost all persistent: after one failure another call is right \moralGNextOne\% of the time and a person \moralGPersonOne\%. These questions carry \fbMoralShareWeight\% of GPT-4o's one-failure cases and \fbMoralShareGap\% of the pooled one-failure gap. Most of it comes from the \mkAn questions on which both scenarios are wrong: GPT-4o's free-text protocol gives that answer \mkAFree\% of the time, while people give it \mkAPeople\% of the time (Appendix~\ref{app:moral}), and these questions alone account for \fbMoralAShareGap\% of the pooled one-failure gap. GPT-4o's free-text protocol never answers \gNever questions correctly in up to \cbRuns tries, \gNeverMoral of them moral scenarios, and people are right on those questions \gHumanNever\% of the time.

Outside moral scenarios people are weaker (\mathH\% in mathematics), and some of GPT-4o's mistakes are slips that a second call corrects. On the \fbNmNq other questions, after one failure another call is right \fbNmRetryOne\% of the time and a person \fbNmPersonOne\% (difference \fbNmPMinusRetryOne points, 95\% interval from \fbNmPMinusRetryOneLo to \fbNmPMinusRetryOneHi); in mathematics alone, \mathGNextOne\% and \mathGPersonOne\%. From the second failure on the person leads. After three failures another call is right \fbNmRetryThree\% of the time and a person \fbNmPersonThree\% (difference \fbNmPMinusRetryThree points, \fbNmPMinusRetryThreeLo--\fbNmPMinusRetryThreeHi), and in mathematics \mathGNextThree\% against \mathGPersonThree\%. From one to three failures the person's lead grows by \fbNmGrowth points outside moral scenarios (\fbNmGrowthLo--\fbNmGrowthHi) and by \fbMathGrowth points in mathematics (\fbMathGrowthLo--\fbMathGrowthHi), while people's accuracy on these failures stays near a third. Part of the rise in the pooled person rate in Figure~\ref{fig:askagain} comes from composition, as moral scenarios take a larger share of the remaining failures. Holding the subjects at their one-failure weights, a person is right \fbCompPerson\% of the time after three failures and another call \fbCompRetry\%. In conceptual physics GPT-4o rarely fails, and the effective number of questions behind its one-failure estimate is \fbPhysNeffOne, too few to read that subject on its own.

Table~\ref{tab:open} repeats the comparison for the six open models, using their exact answer distributions. Averaged over the models, another call after one failure is right \lmCbRetryOne\% of the time on the ChatBench questions, while a person is right \lmCbPersonOne\%; on the wisdom-of-crowds questions the figures are \lmCrRetryOne\% and \lmCrPersonOne\%. The difference is \rbCbGapOne points on ChatBench (95\% interval \rbCbGapOneLo--\rbCbGapOneHi) and \rbCrGapOne points on the wisdom-of-crowds questions (\rbCrGapOneLo--\rbCrGapOneHi). After three failures, another call is right \lmCbRetryThree\% and \lmCrRetryThree\% of the time, and a person \lmCbPersonThree\% and \lmCrPersonThree\%. The person beats the retry for every model on both question sets, by at least \rbCbMinGapOne points on ChatBench and \rbCrMinGapOne points on the wisdom-of-crowds questions. Unlike GPT-4o's free-text answers, the open models answer with a letter and no worked solution, and their mistakes in mathematics persist as well: on the ChatBench mathematics questions the difference after one failure is \rbCbMathGapOne points (\rbCbMathGapOneLo--\rbCbMathGapOneHi). Without the idioms domain of the wisdom-of-crowds game it is \rbCrNiGapOne points (\rbCrNiGapOneLo--\rbCrNiGapOneHi). Writing out reasoning does not remove the pattern. When Llama-3.1-8B reasons briefly before answering, its accuracy rises to \rzLCbX\% on the sampled ChatBench questions and \rzLCrX\% on the wisdom-of-crowds questions, and the correlation between two calls falls to \rzLCbRho and \rzLCrRho. After one failure another call is still right only \rzLCbRetryOne\% and \rzLCrRetryOne\% of the time, against \rzLCbPersonOne\% and \rzLCrPersonOne\% for a person, and after three failures \rzLCbRetryThree\% and \rzLCrRetryThree\% against \rzLCbPersonThree\% and \rzLCrPersonThree\%. Two wrong answers that both state a letter pick the same option \rzLCbSameWrong\% and \rzLCrSameWrong\% of the time. Qwen2.5-7B with reasoning gives the same ordering: after one failure another call is right \rzQCbRetryOne\% and \rzQCrRetryOne\% of the time and a person \rzQCbPersonOne\% and \rzQCrPersonOne\%, and after three failures \rzQCbRetryThree\% and \rzQCrRetryThree\% against \rzQCbPersonThree\% and \rzQCrPersonThree\%. Using only the answers people gave in the first phase of ChatBench, before any chatbot, changes little: after one failed GPT-4o call a person is right \phOnePersonOne\% of the time (\phOnePooledOne\% with all answers on the same \phOneNq questions) and after three \phOnePersonThree\%.

\paragraph{Which force dominates.} The widening of the person's lead does not by itself separate the two forces, because it comes mostly from the retry's collapse. A random guess, right 25\% of the time on four-option questions at every depth, gains \dyNmGrowthChance points on the retry from one to three GPT-4o failures outside moral scenarios, about as much as a person (\dyNmGrowthPerson points). After failures of the open models on ChatBench, a guess gains \dyOpCbGrowthChance points and a person \dyOpCbGrowthPerson. What a person adds beyond a blind guess is the level. After three failures a person is right \dyPmcThree points more often than a guess on all ChatBench questions (\dyPmcThreeLo--\dyPmcThreeHi), \dyNmPmcThree points outside moral scenarios (\dyNmPmcThreeLo--\dyNmPmcThreeHi) and \dyMathPmcThree points in mathematics (from \dyMathPmcThreeLo{} to \dyMathPmcThreeHi). After three failures of an open model, the margin is \dyOpCbPmc points on ChatBench and \dyOpCrPmc points on the wisdom-of-crowds questions.

The slope of people's success on the model's among the remaining questions separates the forces (Corollary~\ref{cor:sign}). On fresh ChatBench questions the slope for GPT-4o is \cdSlopeZero (95\% interval \cdSlopeZeroLo to \cdSlopeZeroHi). Among the questions GPT-4o has failed once it is \cdSlopeOne (\cdSlopeOneLo to \cdSlopeOneHi), and after three failures \cdSlopeThree (\cdSlopeThreeLo to \cdSlopeThreeHi). The questions GPT-4o fails most persistently are the ones people find easier, which no common scale of difficulty can produce. The reversal comes from the kind of question: GPT-4o's most persistent failures are moral scenarios, on which people are right \moralGPersonOne\% of the time, and its failures in mathematics, where people are right \mathGPersonOne\% of the time, are the ones a retry sometimes corrects. The difference between moral scenarios and the other questions accounts for \cdMoralShareCovOne\% of the negative covariance after one failure and \cdMoralShareCovThree\% after three. Within the other subjects the slope does not reverse but falls to about zero. Outside moral scenarios it is \cdNmSlopeZero on fresh questions (\cdNmSlopeZeroLo to \cdNmSlopeZeroHi), \cdNmSlopeOne after one failure (\cdNmSlopeOneLo to \cdNmSlopeOneHi) and \cdNmSlopeThree after three (\cdNmSlopeThreeLo to \cdNmSlopeThreeHi); the change from fresh questions to one failure is \cdNmSlopeChangeOne (\cdNmSlopeChangeOneLo to \cdNmSlopeChangeOneHi). In mathematics the slope falls from \cdMathSlopeZero on fresh questions to \cdMathSlopeOne after one failure and \cdMathSlopeThree after three. People's accuracy still varies across the failed questions, with a standard deviation of \cdNmSdHOne points after one failure outside moral scenarios (\cdNmSdHOneLo to \cdNmSdHOneHi), so a slope of zero does not come from everyone guessing.

The two forces act at different depths. The first failure is news about the question. Outside moral scenarios people are right \cdNmPersonZero\% of the time on fresh questions and \cdNmPersonOne\% on the questions GPT-4o has failed once. A score of how hard other models find each question, built from the six open models' chances of a right answer and the subject, predicts \cdIxNmPersonCommonOne of those \cdNmPersonDropOne points (Appendix~\ref{app:estimators}). Further failures are news about the model. People's accuracy stays at \cdNmPersonThree\% after three failures, while another call's falls from \cdNmRetryOne\% to \cdNmRetryThree\%, below a random guess. Other models share little of GPT-4o's failure pattern. On all questions the score explains \cdIxRsq\% of the variation in GPT-4o's success, and \cdIxSpecShareOne\% of the accuracy GPT-4o loses after one failure lies beyond what the score predicts (\cdIxSpecShareOneLo--\cdIxSpecShareOneHi).

Llama-3.1-8B, the weaker model, differs. The slope for its stored free-text calls stays positive at every depth: \cdLlSlopeZero on fresh questions, \cdLlSlopeOne after one failure (\cdLlSlopeOneLo to \cdLlSlopeOneHi) and \cdLlSlopeThree after three (\cdLlSlopeThreeLo to \cdLlSlopeThreeHi). People's accuracy keeps falling, from \cdLlPersonOne\% after one failure to \cdLlPersonThree\% after three, so each of its failures still marks a question that people find harder. For the six open models the mean slope falls from \cdOpCbSlopeZero on fresh ChatBench questions to \cdOpCbSlopeOne after one failure and \cdOpCbSlopeThree after three, and from \cdOpCrSlopeZero to \cdOpCrSlopeOne and \cdOpCrSlopeThree on the wisdom-of-crowds questions. The slope is positive for \cdOpCbNPosOne of the six models after one failure and \cdOpCbNPosThree after three on ChatBench, and for \cdOpCrNPosOne and \cdOpCrNPosThree on the wisdom-of-crowds questions.

The forecast of Equation~\eqref{eq:forecast} accumulates the changes in the slope in points of accuracy. On fresh ChatBench questions, people's share right rises by \dyBtB points for each point of GPT-4o's share right. If that relation held on the questions GPT-4o keeps failing, a person would be right \dyBtFcThree\% of the time after three failures; the observed rate is \dyBtObsThree\% (difference \dyBtDevThree points, \dyBtDevThreeLo--\dyBtDevThreeHi). Outside moral scenarios the relation is steeper (\dyNmBtB) and forecasts \dyNmBtFcThree\% against an observed \dyNmBtObsThree\% (\dyNmBtDevThree points, \dyNmBtDevThreeLo--\dyNmBtDevThreeHi). In mathematics it forecasts \dyMathBtFcThree\%, about the accuracy of a random guess, against an observed \dyMathBtObsThree\% (\dyMathBtDevThree points, \dyMathBtDevThreeLo--\dyMathBtDevThreeHi). People hold up better on the questions GPT-4o keeps failing than its fresh-question relation with people implies. Fitted on a random half of the questions and applied to the other half, the relation orders the person and another call correctly after three failures in \dyBtSplitOrderThree\% of splits on all questions, \dyNmBtSplitOrderThree\% outside moral scenarios and \dyMathBtSplitOrderThree\% in mathematics. Its forecast falls short of the observed person by \dyBtSplitDevThree, \dyNmBtSplitDevThree and \dyMathBtSplitDevThree points on average. After one failure, where the two are nearly tied outside moral scenarios, the order is right in \dyBtSplitOrderOne\%, \dyNmBtSplitOrderOne\% and \dyMathBtSplitOrderOne\% of splits. For the open models, whose errors on these questions are spread more evenly, the departure is small but positive for all \dyOpCbNPos models on both question sets (\dyOpCbDevThree and \dyOpCrDevThree points). For Llama-3.1-8B's stored free-text calls the person follows the forecast on all questions (departure \dyLlBtDevThree points, from \dyLlBtDevThreeLo{} to \dyLlBtDevThreeHi) and slightly above it outside moral scenarios (\dyLlNmBtDevThree points, \dyLlNmBtDevThreeLo--\dyLlNmBtDevThreeHi). For no model does the interval of the departure lie below zero. The evidence supports H2-B over H2-A for GPT-4o: among the questions it has failed, the relation with people's success reverses on all questions and falls to about zero outside moral scenarios, and people's accuracy stops falling after the first failure. For Llama-3.1-8B's stored calls it supports H2-A: the relation stays positive and people lose accuracy with every failure, although they remain ahead of another call. For the open models the sign of the relation after failures differs across models and question sets, and we draw no verdict. Where a person starts behind, as against GPT-4o in mathematics and against the open models on the wisdom-of-crowds questions, the person overtakes another call within one or two failures.

\begin{table}[t]
\centering
\caption{Ask again or ask someone else, six open models (exact answer distributions, temperature 0.7). Columns 4--8: chance that the next answer is right after one failed call of the model, when the next answer comes from the same model and prompt, the same model with the options rotated, the same model with another persona, a model from another developer (mean over the other five), or a randomly drawn person. Last column: another call versus a person after three failed calls.}
\label{tab:open}
\scriptsize
\setlength{\tabcolsep}{4pt}
\begin{tabular}{lrrrrrrrr}
\toprule
 & & & \multicolumn{5}{c}{Right after one failure (\%), next answer from} & After three \\
\cmidrule(lr){4-8}
Model & Accuracy (\%) & $\rho$ & Same model & Rotated options & Other persona & Other developer & Person & Model / person \\
\midrule
\multicolumn{9}{l}{\emph{ChatBench questions (people: ChatBench participants answering alone)}}\\
Llama-3.1-8B (Meta) & 44.6 & 0.63 & 16.6 & 26.4 & 18.7 & 33.1 & 56.9 & 9.2 / 58.0 \\
Mistral-7B-v0.3 (Mistral AI) & 37.6 & 0.79 & 8.0 & 26.7 & 9.6 & 36.5 & 57.4 & 3.4 / 57.3 \\
OLMo-2-7B (AI2) & 36.4 & 0.66 & 12.3 & 21.8 & 14.9 & 35.8 & 57.2 & 6.6 / 57.1 \\
Phi-4-mini (Microsoft) & 41.8 & 0.65 & 14.8 & 31.2 & 15.3 & 33.6 & 56.4 & 7.6 / 57.7 \\
Qwen2.5-7B (Alibaba) & 52.5 & 0.85 & 7.9 & 33.8 & 10.5 & 27.4 & 57.3 & 3.1 / 57.3 \\
Gemma-2-9B (Google) & 52.6 & 0.85 & 7.8 & 31.8 & 10.1 & 28.3 & 55.9 & 2.9 / 56.4 \\
\midrule
\multicolumn{9}{l}{\emph{Wisdom-of-crowds multiple-choice questions (people: control condition)}}\\
Llama-3.1-8B (Meta) & 64.1 & 0.70 & 19.2 & 33.8 & 18.4 & 39.8 & 49.2 & 11.0 / 48.0 \\
Mistral-7B-v0.3 (Mistral AI) & 61.5 & 0.84 & 9.7 & 32.1 & 10.7 & 43.9 & 52.3 & 3.8 / 51.5 \\
OLMo-2-7B (AI2) & 67.4 & 0.86 & 9.7 & 20.3 & 13.3 & 38.4 & 49.6 & 4.0 / 49.0 \\
Phi-4-mini (Microsoft) & 61.8 & 0.77 & 14.4 & 23.1 & 14.1 & 45.2 & 49.5 & 6.6 / 48.6 \\
Qwen2.5-7B (Alibaba) & 77.4 & 0.93 & 5.6 & 31.9 & 7.5 & 26.3 & 46.2 & 2.3 / 46.0 \\
Gemma-2-9B (Google) & 75.2 & 0.87 & 9.9 & 26.4 & 13.4 & 26.6 & 47.6 & 3.6 / 47.6 \\
\bottomrule
\end{tabular}
\end{table}

\subsection{Which second source: accuracy and overlap}

Another call to the same protocol is only one of the machine alternatives. Table~\ref{tab:fallback} compares every source in ChatBench on the same GPT-4o free-text failures. Asking GPT-4o for a letter only, without examples, barely helps: it is right \fbZeroOne\% of the time after one failure. Asking it for a letter after five solved examples from the same subject is different. This protocol is right \fbFewOne\% of the time after one failure and \fbFewThree\% after three. The estimates do not separate it from a person (person minus protocol after one failure \fbPMinusFewOne points, \fbPMinusFewOneLo to \fbPMinusFewOneHi; after three \fbPMinusFewThree, \fbPMinusFewThreeLo to \fbPMinusFewThreeHi), and outside moral scenarios the protocol is right \fbNmFewThree\% of the time after three failures against \fbNmPersonThree\% for a person. Llama-3.1-8B in free text is right \fbLlamaOne\% of the time after GPT-4o fails. In the other direction, after a Llama-3.1-8B failure GPT-4o is right \fbLfirstGpt\% of the time and a person \fbLfirstPerson\%: a more accurate model with different errors is the better check on a weaker one.

\begin{table}[t]
\centering
\caption{Which second source after GPT-4o's free-text answer fails (ChatBench). Accuracy: share right on a first answer. Overlap penalty: $\mathrm{Cov}(p,q)/(1-X)$ in Proposition~\ref{prop:one}, the accuracy a source loses on GPT-4o's failures. Right after a failure: chance that the source's next answer is right after one or three failed GPT-4o free-text calls, on all \cbNq questions and on the \fbNmNq questions outside moral scenarios. Each column holds the failed questions fixed across rows.}
\label{tab:fallback}
\footnotesize
\setlength{\tabcolsep}{4pt}
\begin{tabular}{lrrrrrr}
\toprule
 & & & \multicolumn{2}{c}{All questions} & \multicolumn{2}{c}{Without moral scenarios} \\
\cmidrule(lr){4-5}\cmidrule(lr){6-7}
Second source & Accuracy & Overlap penalty & One failure & Three failures & One failure & Three failures \\
\midrule
\multicolumn{7}{l}{\emph{Stored ChatBench protocols and people}}\\
GPT-4o, free text again & 87.0 & 66.2 & 20.8 & 7.4 & 31.6 & 13.4 \\
GPT-4o, letter only & 68.4 & 44.1 & 24.4 & 15.0 & 34.5 & 26.7 \\
GPT-4o, letter, five examples & 71.0 & 15.3 & 55.7 & 60.0 & 40.4 & 37.9 \\
Llama-3.1-8B, free text & 63.9 & 28.9 & 35.0 & 35.0 & 27.3 & 21.8 \\
Llama-3.1-8B, letter only & 41.5 & 17.8 & 23.6 & 20.0 & 29.1 & 26.4 \\
Llama-3.1-8B, letter, five examples & 39.2 & 17.0 & 22.2 & 21.5 & 27.4 & 28.5 \\
A randomly drawn person & 58.7 & 7.6 & 51.1 & 55.9 & 33.9 & 34.2 \\
\midrule
\multicolumn{7}{l}{\emph{Open models, letter answers at temperature 0.7}}\\
Llama-3.1-8B (Meta) & 44.6 & 13.7 & 30.9 & 28.2 & 32.9 & 31.5 \\
Mistral-7B-v0.3 (Mistral AI) & 37.6 & 5.2 & 32.5 & 35.9 & 19.8 & 14.9 \\
OLMo-2-7B (AI2) & 36.4 & \ensuremath{-}10.8 & 47.2 & 55.2 & 35.4 & 39.9 \\
Phi-4-mini (Microsoft) & 41.8 & 16.4 & 25.4 & 22.3 & 29.6 & 30.6 \\
Qwen2.5-7B (Alibaba) & 52.5 & 10.9 & 41.6 & 41.5 & 32.9 & 23.8 \\
Gemma-2-9B (Google) & 52.6 & 13.5 & 39.1 & 41.4 & 40.9 & 43.8 \\
\bottomrule
\end{tabular}
\end{table}

The ledger of Equation~\eqref{eq:after} explains the ranking. Another free-text call from GPT-4o has the highest accuracy, \lgAccGfree\%, and the largest overlap penalty, \lgPenGfree points. The letter-only protocol shares most of the free-text protocol's failures (penalty \lgPenGzero). The protocol with five examples, which gives the model information that the other protocols lack, has a penalty of \lgPenGfew, and a person, at \lgPenPerson, has the smallest penalty of the stored sources. For the person against another call, Equation~\eqref{eq:cross} combines an accuracy disadvantage of \dcAccGapAbs points with a difference in overlap of \dcPenGap points, a lead of \gGapOne points. A person's value lies in the second term, and a machine source can match it when it gives up less on the first.

The lower panel of Table~\ref{tab:fallback} adds the six open models and shows why both terms matter. OLMo-2-7B has a negative overlap penalty, \opOlmoPen points: it is right more often on GPT-4o's failures than on average. It puts \opOlmoA\% of its probability on option A in moral scenarios, \opOlmoAwrong\% even where A is wrong, and GPT-4o's free-text failures concentrate on questions whose answer is A. A response preference can look like complementary knowledge on another protocol's failures. Mistral-7B also has a smaller penalty than a person (\opMistralPen points), though its lower accuracy leaves it well behind on GPT-4o's failures; neither term alone ranks the sources. Outside moral scenarios, two of the small open models are right more often than a person after three GPT-4o failures (Gemma-2-9B \opGemmaNmThree\% and OLMo-2-7B \opOlmoNmThree\%, against \fbNmPersonThree\%).

People keep value where machine sources fail together, though a capable model outside the failed set can do better. One draw from each of the six stored protocols (three from GPT-4o, three from Llama-3.1-8B) fails on a question with probability \bsSixShare\% (effective number of questions \bsSixNeff). When it does, a person is right \bsSixPerson\% of the time (\bsSixPersonLo--\bsSixPersonHi), where a random guess is right 25\%; with verified failures this adds about \bsSixPerHundred correct answers per 100 questions. When one call from each of the six open models fails, a person is right \bsOpenCbPerson\% of the time on ChatBench (\bsOpenCbLo--\bsOpenCbHi) and \bsOpenCrPerson\% on the wisdom-of-crowds questions (\bsOpenCrLo--\bsOpenCrHi), against \bsOpenCbChanceW\% and \bsOpenCrChanceW\% for a random guess on the same failures. On those ChatBench failures GPT-4o is right \bsOpenCbGpt\% of the time, \bsOpenCbGptMinus points more than a person (\bsOpenCbGptMinusLo--\bsOpenCbGptMinusHi).

\begin{figure}[t]
\centering
\includegraphics[width=\linewidth]{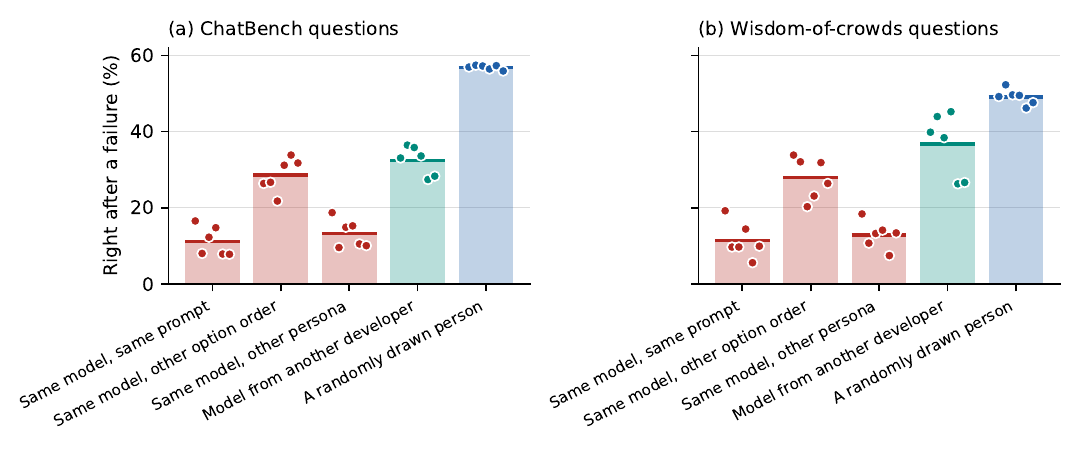}
\caption{Which second source, open models. Bars show the chance that the next answer is right after one failed call of an open model, averaged over the six models (dots are the individual models), at temperature 0.7. Sources from left to right: the same model and prompt again; the same model with the options in another order; the same model with another persona; a model from another developer; a randomly drawn person. Red marks the same model asked again, teal another model and blue a person.}
\label{fig:sources}
\end{figure}

\paragraph{Variations of one open model.} Figure~\ref{fig:sources} compares sources after an open model's first failure. Giving the model another persona leaves its errors in place. The next answer is right \lmCbPersonaOne\% of the time on ChatBench and \lmCrPersonaOne\% on the wisdom-of-crowds questions, close to the \lmCbRetryOne\% and \lmCrRetryOne\% of a plain retry. Two personas of the same model are almost as correlated as two calls (\lmCbPersonaCorr against \lmCbResampleRho on ChatBench, \lmCrPersonaCorr against \lmCrResampleRho on the wisdom-of-crowds questions). Putting the options in another order does more: the next answer is right \lmCbReorderOne\% and \lmCrReorderOne\% of the time, and two orders of the same model correlate at only \lmCbOrderCorr and \lmCrOrderCorr. Language models are known to prefer particular option letters regardless of content \citep{zheng2024selectors}, and a new order changes both the position and the letter of each option. It does not supply the missing knowledge: a person is right more often than the reordered model for \lmCbPersonBeatsReorder of the \lmCbNmodels models on ChatBench and \lmCrPersonBeatsReorder of \lmCrNmodels on the wisdom-of-crowds questions.

\begin{figure}[t]
\centering
\includegraphics[width=\linewidth]{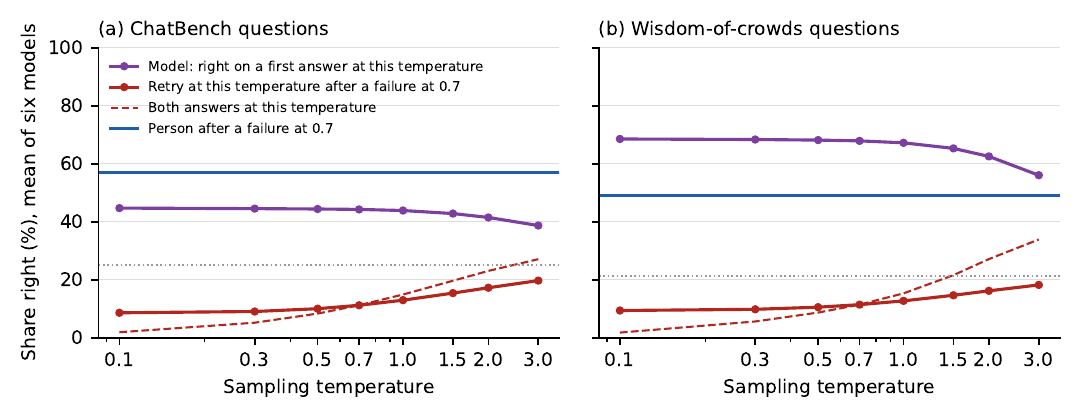}
\caption{Sampling temperature trades accuracy for persistence. Means over the six open models. Purple: share right on a first answer at each temperature. Solid red: a retry at each temperature after a failed first answer at 0.7. Dashed red: both answers at each temperature. Blue: a person after a failed first answer at 0.7. The dotted line is the accuracy of a random guess, averaged over questions.}
\label{fig:temperature}
\end{figure}

Raising the sampling temperature for the retry helps a little (Figure~\ref{fig:temperature}). After a failure at temperature 0.7, a retry at temperature 3.0 is right \tmCbRetryOnlyThree\% of the time on ChatBench and \tmCrRetryOnlyThree\% on the wisdom-of-crowds questions, against \lmCbRetryOne\% and \lmCrRetryOne\% at 0.7, and no model exceeds \tmCbRetryOnlyThreeMax\% and \tmCrRetryOnlyThreeMax\%. Drawing both answers at a high temperature lowers persistence further (\tmCbBothThree\% and \tmCrBothThree\% after a failure, both at 3.0), but only by making the first answer worse: its accuracy falls from \tmCbFirstMain\% to \tmCbFirstThree\% on ChatBench and from \tmCrFirstMain\% to \tmCrFirstThree\% on the wisdom-of-crowds questions. Randomness makes a model's errors less persistent while making its answers less accurate.

\paragraph{Models from other developers.} After an open model's first failure, a model from another developer is right \lmCbOtherOne\% of the time on ChatBench and \lmCrOtherOne\% on the wisdom-of-crowds questions. Appendix Table~\ref{tab:pairs} reports every pair of models. Two different models are much less correlated than two calls of one model (\lmCbCrossCorr against \lmCbResampleRho on ChatBench, \lmCrCrossCorr against \lmCrResampleRho on the wisdom-of-crowds questions), but more correlated than two people (\hRho and \simRhoControl), in line with evidence that models from different developers share many errors \citep{kim2025correlated,goel2025alike}. A person is right more often than the average model from another developer for \lmCbPersonBeatsOther of the \lmCbNmodels models on ChatBench and \lmCrPersonBeatsOther of \lmCrNmodels on the wisdom-of-crowds questions. Single pairs can reverse the order where the second model is far more accurate: after a failure of Mistral-7B or Phi-4-mini on the wisdom-of-crowds questions, Qwen2.5-7B is right more often than a person. Mixing developers can build a crowd of models where the models know the material. A plurality of one call from each of the six models is right \lmCrVoteMixed\% of the time on the wisdom-of-crowds questions, about as often as six people (\lmCrVoteSixPeople\%), but only \lmCbVoteMixed\% of the time on ChatBench, against \lmCbVoteSixPeople\% for six people.

Across these comparisons, a source gains on another call to the extent that it does not share the failed protocol's errors, and whether it also does better than a person depends on both terms of the ledger. Can a designer pick the best machine fallback from data like these? For each open model we chose a fallback among the other five models and the failed model's other prompts, using a random half of the questions, either by standalone accuracy or by accuracy on the failed model's failures. We evaluated the choice on the other half, over 500 random splits. Choosing by the record on failures did not reliably beat choosing by accuracy (difference \hoCbGain points on ChatBench, from \hoCbGainLo to \hoCbGainHi across splits; \hoCrGain on the wisdom-of-crowds questions, from \hoCrGainLo to \hoCrGainHi). On the held-out ChatBench failures the chosen fallback was right \hoCbFail\% of the time and a person \hoCbPerson\%; on the wisdom-of-crowds questions, \hoCrFail\% and \hoCrPerson\%.

\subsection{Crowds and repetition}

\begin{figure}[t]
\centering
\includegraphics[width=\linewidth]{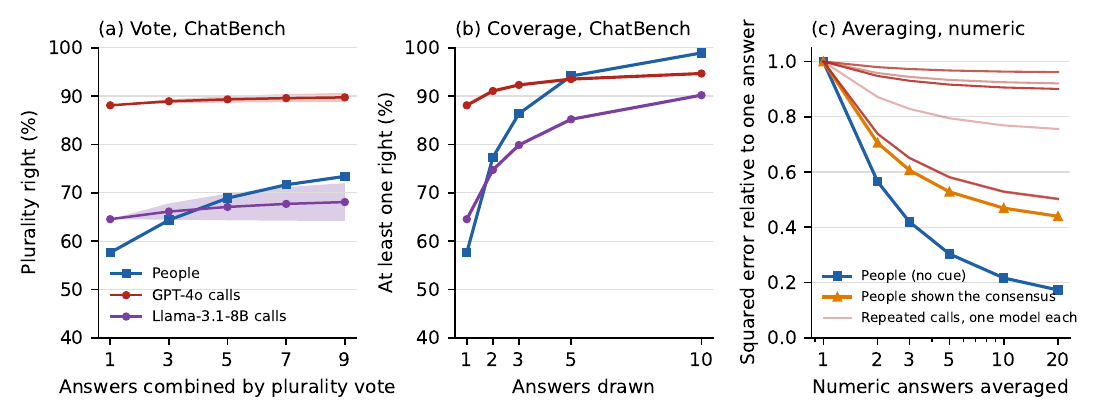}
\caption{Crowds and repetition. (a) Plurality vote of $n$ answers on the \ciNq ChatBench questions with at least ten respondents: people (blue squares) and calls to GPT-4o (red) and Llama-3.1-8B (purple). ChatBench stores only whether each call was correct, so the model lines are the midpoints of two exact cases (shaded): all wrong answers on one option, or spread at random over the three wrong options. (b) Share of the same questions on which at least one of $n$ answers is right. (c) Numeric questions: squared error of the average of $n$ answers relative to one answer, for players without a cue (blue squares), players shown the consensus (orange triangles), and repeated calls to each open model (red lines).}
\label{fig:crowds}
\end{figure}

The same difference decides what a group of answers is worth (Figure~\ref{fig:crowds}). On the \ciNq ChatBench questions with at least ten respondents, a plurality vote of people rises from \ciXPeople\% with one person to \ciVoteThreePeople\% with three and \ciVoteNinePeople\% with nine. A plurality of nine GPT-4o calls reaches between \ciVoteNineGLo\% and \ciVoteNineGHi\%, close to the \ciXG\% of one call, and nine Llama-3.1-8B calls between \ciVoteNineLLo\% and \ciVoteNineLHi\%, against \ciXL\% for one. When a reviewer can recognize the right answer among several, what matters is whether at least one is right. Five people reach \ciCovFivePeople\% and five GPT-4o calls \ciCovFiveG\%; with ten answers, people reach \ciCovTenPeople\% and GPT-4o \ciCovTenG\%. Five people who are each right \ciXPeople\% of the time cover as many questions as five calls of a model that is right \ciXG\% of the time.

On the numeric questions, the average of twenty players' estimates has \simMseRatioPeopleTwenty\% of the squared error of a single estimate, while the average of twenty calls to the same open model keeps \simMseRatioModelsTwenty\% of it. That figure is the mean of the six models' ratios; the ratio of their mean errors is \simMseRatioModelsTwentyPooled\%. The open models start from a better place on these well-known facts: one call has a mean squared standardized error of \simMseModelsOne, against \simMsePeopleOne for one player, so the average of twenty calls (\simMseModelsTwenty) and the average of twenty players (\simMsePeopleTwenty) end up close. Where a model is far off, the crowd is the better check. On the \simFarN model-question pairs where an open model's average answer misses by more than one spread of the players' answers, the median of the control players is closer to the truth in \simFarCrowdCloser\% of cases. Because selecting extreme model answers favors the crowd by regression to the mean, we also select the cases on half of each model's calls and compare the median of the other half with the crowd's median: the crowd is closer in \simFarSplitCloser\% of \simFarSplitN cases.

\subsection{Shared information}
\label{sec:shared}

Hypothesis~\ref{h:shared} concerns information that a checker shares with the source it checks. Players in the wisdom-of-crowds game were randomly assigned to see no cue or one of three cues about earlier answers. Players shown the consensus were more accurate than players without a cue (\simXConsensus\% against \simXControl\% on the multiple-choice questions). They were also much less independent of each other: the correlation between two players' correctness rose from \simRhoControl to \simRhoConsensus, and two wrong players picked the same wrong option \simSameWrongConsensus\% of the time instead of \simSameWrongControl\%. On the numeric questions, the consensus cue cut the noise share of players' error from \simNoiseSharePeople\% to \simNoiseShareConsensus\%.

Table~\ref{tab:cues} holds the failed source fixed in each row and varies the checker. A cue helps a player check someone who saw no cue. After a control player's failure, a player shown the consensus was right \scCtrlCons\% of the time, against \scCtrlCtrl\% for another control player. With an open model as the failed source, the cued players were right \scAiCons\% (consensus) and \scAiRecent\% (most recent) of the time, against \scAiCtrl\% for control players. The benefit shrinks or reverses when the failed player had the same kind of cue: after a consensus player's failure, another consensus player was right \scConsCons\% of the time and a control player \scConsCtrl\%. The difference between the two effects is \scInter points (\scInterLo--\scInterHi) for the consensus cue; for the most-recent cue the benefit falls from \scCtrlRecentGain to \scRecentRecentGain points, and for the most-confident cue from \scCtrlConfGain to \scConfConfGain. Assignment fixes a rule for displaying earlier answers, not their content. When a cue's effect varies across questions, a cued player's failure also selects questions on which the cue helped less, which can lower the benefit in the cued row even without shared content (Appendix~\ref{app:proofs}). The test of shared information therefore compares what players actually saw.

The cue records allow a direct test. Within a condition and a question, we compare pairs of players who saw the same set of displayed answers with pairs who saw different sets. We average the within-question rates with the same weights for both kinds of pair, the number of failed first players on the question, so that the two rates describe the same questions. In the most-recent condition, after a player's failure, another player who had seen the same answers was right \ccRecentSame\% of the time and one who had seen different answers \ccRecentDiff\% (difference \ccRecentGap points, \ccRecentGapLo to \ccRecentGapHi). The first repeated the failed player's wrong option \ccRecentRepSame\% of the time, the second \ccRecentRepDiff\%. In the most-confident condition the difference is \ccConfGap points (\ccConfGapLo to \ccConfGapHi), and the failed player's wrong option is repeated \ccConfRepGap points more often (\ccConfRepGapLo--\ccConfRepGapHi). In the consensus condition, where \ccConsShareSame\% of the pairs with a failed first player saw the same answers and contrasts are rare, it is \ccConsGap points (\ccConsGapLo to \ccConsGapHi). The comparison holds the question and the display rule fixed and varies what the two players saw. Players who shared the failed player's information were worse checks and repeated the same mistakes, as repeated calls to a model do. Hypothesis~\ref{h:shared} is supported for the two conditions in which displayed content varied enough to compare, by a wide margin for the most recent answers and a narrow one for the most confident.

\begin{table}[t]
\centering
\caption{Shared cues and the value of a check (wisdom-of-crowds multiple-choice questions, \scNq questions). Each cell is the chance that a player in the column's condition is right, given that the row's first source was wrong on the same question. Same-condition cells use two different players. Open model: mean over the six models at temperature 0.7.}
\label{tab:cues}
\small
\begin{tabular}{lrrrr}
\toprule
 & \multicolumn{4}{c}{Second answer from a player who saw} \\
\cmidrule(lr){2-5}
First answer wrong, from & No cue & Consensus & Most recent & Most confident \\
\midrule
A player who saw no cue & \scCtrlCtrl & \scCtrlCons & \scCtrlRecent & \scCtrlConf \\
A player who saw the consensus & \scConsCtrl & \scConsCons & \scConsRecent & \scConsConf \\
A player who saw the most recent answers & \scRecentCtrl & \scRecentCons & \scRecentRecent & \scRecentConf \\
A player who saw the most confident answers & \scConfCtrl & \scConfCons & \scConfRecent & \scConfConf \\
An open model & \scAiCtrl & \scAiCons & \scAiRecent & \scAiConf \\
\bottomrule
\end{tabular}
\end{table}

\subsection{Agreement as weak corroboration}

When no test reveals whether an answer is right, a second answer checks the first by agreeing or disagreeing with it. A retry flags only \soCbRetryFlagWrong\% of an open model's wrong answers on ChatBench and \soCrRetryFlagWrong\% on the wisdom-of-crowds questions, because it usually repeats them. A person flags \soCbPersonFlagWrong\% and \soCrPersonFlagWrong\% (differences \soCbDiffFlagWrong points, \soCbDiffFlagWrongLo--\soCbDiffFlagWrongHi, and \soCrDiffFlagWrong points, \soCrDiffFlagWrongLo--\soCrDiffFlagWrongHi). Agreement with a retry therefore says little. A first answer is wrong \soCbFirstErr\% of the time on ChatBench, and still \soCbRetryErrAgreed\% of the time when a retry agrees with it; when a person agrees, \soCbPersonErrAgreed\%. On the wisdom-of-crowds questions the figures are \soCrFirstErr\%, \soCrRetryErrAgreed\% and \soCrPersonErrAgreed\%. Another persona (\soCbPersonaErrAgreed\% on ChatBench), another option order (\soCbReorderErrAgreed\%) and another developer's model (\soCbOtherErrAgreed\%) lie in between. The person's independence has a price. A person also disagrees with \soCbPersonFlagRight\% of the model's right answers on ChatBench, against \soCbRetryFlagRight\% for a retry, so a person flags \hcCbPersonFlagAll\% of all first answers against \hcCbRetryFlagAll\% for a retry. On the wisdom-of-crowds questions a person's flag points to an actual error less often than a retry's (\hcCrPersonPrec\% against \hcCrRetryPrec\%). A disagreement with a person calls for a closer look rather than an automatic override, and producing the person's answer takes human effort on every case. The robust advantage of the person's check is on the other side: answers that a person agrees with are much more often right.

Disagreement among a model's own calls still helps decide where to send scarce human effort. Consider a rule that accepts an answer when two calls agree and otherwise sends the question to a person whose answer is final. The rule sends \hcCbWorkload\% of questions to a person on ChatBench and \hcCrWorkload\% on the wisdom-of-crowds questions, and its final accuracy is \hcCbDisagree\% and \hcCrDisagree\%. Sending the same share of questions to a person at random gives \hcCbRandom\% and \hcCrRandom\%, and sending the answers to which the model gave the lowest probability gives \hcCbConf\% and \hcCrConf\%; one call alone is right \hcCbSingle\% and \hcCrSingle\% of the time. Disagreement-triggered review misses most errors, but it sends people better cases than chance, about as well as a confidence threshold on a single call.

Escalating only when a model's own answers disagree misses the errors that matter most. The most likely answer of an open model is wrong on \lmCbModeErr\% of the ChatBench questions and \lmCrModeErr\% of the wisdom-of-crowds questions. Among these errors, \lmCbConfErr\% and \lmCrConfErr\% carry at least 80\% of the model's probability; for such an error, two calls agree on the wrong answer at least 64\% of the time and five calls all repeat it at least 32\% of the time. A model's consistency does carry some information: the probability it puts on its most likely answer separates right from wrong answers with an area under the curve of \lmCbAuc on ChatBench and \lmCrAuc on the wisdom-of-crowds questions. But it misses the errors that a retry is least likely to fix. On these confident errors, a randomly drawn person is right \lmCbPeopleConfErr\% of the time on ChatBench and \lmCrPeopleConfErr\% on the wisdom-of-crowds questions.

\subsection{When failures can be verified}

When a perfect test reveals whether each machine answer is right, as when code must pass its tests, a retry is an extra chance before a person rather than a check, and a designer chooses how many attempts to allow and which ones. Table~\ref{tab:policies} compares complete policies on the same ChatBench questions: GPT-4o's free-text protocol answers first, the test accepts the first right answer, and a person who has not seen the earlier answers takes the rest. Sending every failed first answer to a person gives a final accuracy of \vpFreeFinal\% and refers \vpFreeRefer\% of questions. A second free-text attempt raises final accuracy to \vpFreeFreeFinal\% and lowers referrals to \vpFreeFreeRefer\%. Switching the second attempt to the protocol with five examples does better with the same expected number of attempts: final accuracy rises to \vpFreeFewFinal\% (\swFinal points more than repeating free text, \swFinalLo--\swFinalHi) and referrals fall to \vpFreeFewRefer\% (\swReferAbs points fewer, \swReferAbsLo--\swReferAbsHi). Outside moral scenarios the accuracy gain is \swNmFinal points (\swNmFinalLo to \swNmFinalHi), so most of it comes from the moral questions on which the free-text protocol fails persistently.

\begin{table}[t]
\centering
\caption{Policies under perfect verification (ChatBench, \cbNq questions). Machine attempts run in the order listed until one is right; the remaining questions go to one randomly drawn person who has not seen the earlier answers. Free text and five-example letter refer to GPT-4o's protocols.}
\label{tab:policies}
\footnotesize
\begin{tabular}{lrrrr}
\toprule
 & Expected & Referred to & Final & Person right on \\
Machine attempts allowed & attempts & a person (\%) & accuracy (\%) & referrals (\%) \\
\midrule
Free text & \vpFreeAttempts & \vpFreeRefer & \vpFreeFinal & \vpFreePersonRef \\
Free text, free text & \vpFreeFreeAttempts & \vpFreeFreeRefer & \vpFreeFreeFinal & \vpFreeFreePersonRef \\
Free text, five-example letter & \vpFreeFewAttempts & \vpFreeFewRefer & \vpFreeFewFinal & \vpFreeFewPersonRef \\
Free text three times & \vpFreeThreeAttempts & \vpFreeThreeRefer & \vpFreeThreeFinal & \vpFreeThreePersonRef \\
Free text, five-example letter, free text & \vpFreeFewFreeAttempts & \vpFreeFewFreeRefer & \vpFreeFewFreeFinal & \vpFreeFewFreePersonRef \\
\bottomrule
\end{tabular}
\end{table}

The switch also changes the work that reaches people. When the second attempt uses the five-example protocol, the people who receive the remaining questions are right \vpFreeFewPersonRef\% of the time, against \vpFreeFreePersonRef\% when it repeats free text, a drop of \swPersonRefAbs points (\swPersonRefAbsLo--\swPersonRefAbsHi) with the same pool of people. A better upstream protocol here removed the questions people would have solved and left them the hard ones, raising the accuracy of the system while lowering the measured accuracy of its human reviewers. The same depth can thus leave very different work: after two failed attempts, people receiving the questions are right \vpFreeFreePersonRef\% of the time when both attempts were free text and \vpFreeFewPersonRef\% when the second used the five-example protocol. Whether an upstream change lowers or raises reviewers' measured accuracy depends on which questions it removes relative to people's strengths. The absolute contribution of people falls as well, from \hcPerHundredFreeFree to \hcPerHundredFreeFew questions answered correctly by a person per 100 incoming questions, a change in the volume and mix of referrals rather than in people's skill.

The distinction behind this result is between the best last answer and the best attempt before a person. As the last answer, a source is worth its chance of being right, and the same chance counts the referrals it saves. Before a person, what it adds to final accuracy is its chance of being right on questions the person would miss, $\mathbb{E}_k[q(1-h)]$ on the questions that remain. After one GPT-4o failure, the five-example protocol is right \imFewQ\% of the time and adds \imFewQh points of final accuracy over sending the question straight to a person; another free-text call is right \imRetryQ\% of the time and adds \imRetryQh points. Much of what the five-example protocol solves the person would have solved too (\imFewOverlapH points), so its value lies more in saved referrals than in added accuracy. A machine attempt that solves what people miss is worth more before a person than one that solves what people already solve, even at the same rate of success.

How many attempts to allow depends on costs. Let a machine attempt, including its test and delay, cost $c_M$, a referral $c_H$, and a final error $L$. A cap of $K$ free-text attempts costs, per incoming question,
\begin{equation}
C(K)=c_M\sum_{j=0}^{K-1}\mathbb{E}[(1-p)^j]+c_H\,\mathbb{E}[(1-p)^K]+L\,\mathbb{E}[(1-p)^K(1-h)].
\end{equation}
If errors cost nothing beyond the referral ($L=0$), the cost-minimizing cap is \capThreeZero attempt when a referral costs three attempts, \capTenZero when it costs ten, and \capThirtyZero when it costs thirty. When errors are costly the best cap rises (\capTenTen attempts when a referral and an error each cost ten attempts) and soon reaches the ten attempts we examine, because each further attempt is a cheap extra chance and the person remains available after it fails. The ratio of the person's to the retry's success rate, which rises from \ecRatioOne after one GPT-4o failure to \ecRatioThree after three and \ecRatioTen after ten, describes the return per attempt but not where to stop. After one failure, one more attempt followed by a person beats a person now whenever $c_H G_M(1)+L\,\mathbb{E}_1[p(1-h)]>c_M$, with $G_M(1)=\omrGM$ and $\mathbb{E}_1[p(1-h)]=\omrEph$ in our data.

\subsection{People who consult the same AI}

\begin{figure}[t]
\centering
\includegraphics[width=\linewidth]{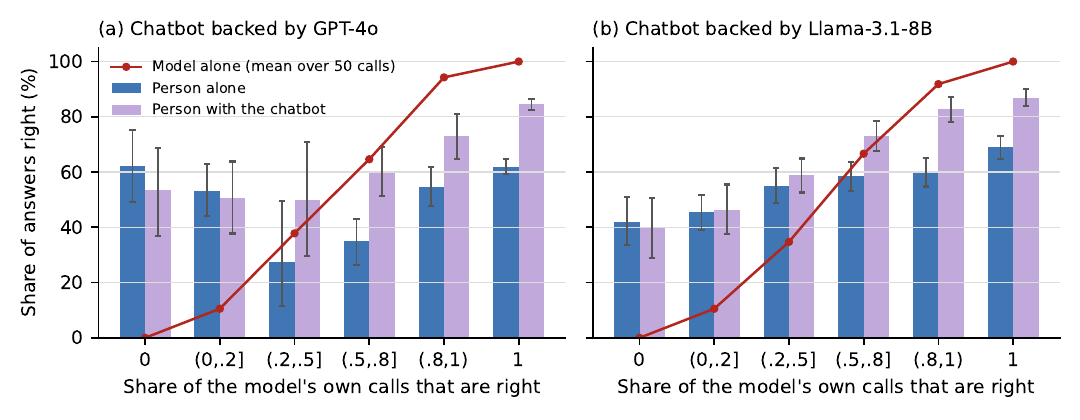}
\caption{People who consult the same AI. Share of answers right for people answering alone (blue) and with a chatbot backed by the model (purple), by the share of the model's own stored free-text calls that are right on the question. Bars are means over questions; error bars are 95\% intervals from resampling questions. Red line: the model alone.}
\label{fig:assisted}
\end{figure}

Figure~\ref{fig:assisted} compares people who answered alone with people who answered with a chatbot backed by the same model. Assisted people were more accurate overall (\asAccAssisted\% with GPT-4o, against \hX\% alone), and their success followed the model's: across questions, the correlation between an assisted person's chance of being right and the model's own was \asCorrAssisted, against \asCorrAlone for people alone. In a regression of correctness on question fixed effects, an indicator for assistance and its interaction with the model's success rate $p(x)$, the interaction is \asSlope (standard error \asSlopeSE, clustered by person). Each ten points of model accuracy on a question add about \asSlopeTen points to the benefit of assistance. Hypothesis~\ref{h:borg} is supported. The fitted effect of assistance at $p(x)=0$ is \asLevel (\asLevelSE).

On the model's failures, the data show no clear change in people's value. After one failed GPT-4o call, an assisted person is right \asAfterOneAssisted\% of the time and an unassisted person \asAfterOneAlone\% (difference \asDiffOne points, \asDiffOneLo to \asDiffOneHi); after three failures, \asAfterThreeAssisted\% and \asAfterThreeAlone\% (\asDiffThree points, \asDiffThreeLo to \asDiffThreeHi). Asking people to answer before they consulted the chatbot made no clear difference on these failures. On the \armNq questions answered in both randomized conditions, assisted people were right \armOneAF\% of the time in the answer-first condition and \armOneDirect\% in the direct-to-AI condition after one failed GPT-4o call (difference \armOneDiff points, \armOneLo to \armOneHi). In the answer-first condition, where the same person answered alone and then with the chatbot, \wpPairs pairs of responses fall on questions that GPT-4o mostly gets wrong ($p(x)\le 0.2$). In \wpRW of them a right answer became wrong after consulting the chatbot and in \wpWR a wrong answer became right, and accuracy moved from \wpAlone\% to \wpWithAI\%. Assisted people moved toward the model where it was right; where it was wrong, some adopted its mistake and others used the conversation to find the answer.

\section{Discussion}
\label{sec:discussion}

\subsection{A second try is not a second opinion}

Ranked by accuracy on fresh questions, GPT-4o beats a typical person by \gXminusH points, and repeating it looks like the cheapest route to a reliable answer. The ranking changes at the moment a check is needed. A failed answer is evidence about the question, and for a protocol that evidence carries over to the next call: the questions it gets wrong once are mostly the questions it keeps getting wrong. The decline of another call's chance follows from selection whenever difficulty varies across questions. The open question was what selection does to everyone else, and there the two forces of Section~\ref{sec:theory} parted. If repeated failures had singled out questions that are hard for any solver, people's success would have kept falling with the model's among the questions that remained. For GPT-4o it did not. Its first failure marked a harder question: outside moral scenarios people's accuracy was \cdNmPersonDropOne points lower on the questions it had failed. Its further failures marked the model. People's accuracy stayed where it was, and the relation between the two sources fell to about zero among the failed questions and reversed once moral scenarios were included. In mathematics a person who was even with another call after one failure was right more than twice as often after three. For Llama-3.1-8B, a weaker model that fails more often, every failure kept marking a question people found harder, and a person still beat another call. In these data, what a failure revealed depended on its depth and on the model: GPT-4o's first failure was mostly about the question, and its repeated failures were mostly about the model.

The comparison across sources locates the advantage in what a source shares with the failed answer rather than in anything peculiar to people. A protocol that gave GPT-4o five solved examples, information its free-text protocol lacked, was competitive with a person as a check on that protocol's failures, and GPT-4o was a better check on Llama-3.1-8B than a person was. Variations that left the failed protocol's answer process in place, another persona or a higher temperature for the retry, bought little, and models from other developers shared many errors \citep{kim2025correlated,goel2025alike}. Overlap can also be negative for reasons unrelated to knowledge: a small model that favors one option letter looked like a good check on GPT-4o's failures because those failures fell on questions with that answer. Among people, players who had seen the same earlier answers as a failed player were worse checks and repeated the same wrong answer, consistent with the narrowing of crowd estimates under social influence \citep{lorenz2011social}. Independence is a relation between a check and the answer it checks, not a property of the checker. Repeated calls to one protocol behave less like a crowd than like a crowd that has already seen the consensus.

\subsection{Implications for research on human-AI complementarity}

Complementarity research holds that people add value to an AI through what they know that the AI does not \citep{fugener2021borgs}, a potential that stems from information and capability asymmetries between the two \citep{hemmer2025complementarity} and that guides which tasks people keep \citep{fugener2026roles}. These accounts describe a fixed set of tasks. When a system checks AI output, the set changes with every failure, and our results show that comparative advantage changes with it. Whether a person overtakes another call depends on how people do on the questions the AI keeps failing, which the standing after one failure does not reveal. The relation between people's and the AI's success among the remaining questions tells which force is at work, and it changed with depth. For GPT-4o it was positive on fresh questions and about zero or reversed among failed ones; for Llama-3.1-8B, a weaker model, it stayed positive. Complementarity therefore needs a dynamic statement. A person complements an AI answer to the extent that the person is accurate on that answer's failures; this quantity equals accuracy net of overlap, changes with the number of failures, and falls when the person shares the information behind the answer. The convergence that \citet{fugener2021borgs} documented under AI advice is one case of shared information; our cue results show a related loss among people who saw the same earlier answers. The answer-level measure that matters for oversight is not average accuracy, on which models already beat many people, but accuracy on the failures of the source being checked. After a GPT-4o failure a person is right about half the time on ChatBench, and where one call from each of six open models fails, a person is still right \bsOpenCbPerson\% of the time. Studies that compare human and AI accuracy, or that measure human-AI team performance on average, miss this quantity.

The same result qualifies models that summarize each decision maker by a single quality. In the multilayer model of \citet{zhong2026integration}, a layer's value is its ability to correct earlier errors normalized by the errors it adds, and higher-quality layers belong later. Our data show that the ability to correct earlier errors is not a property of a layer alone. GPT-4o, the most accurate source in ChatBench, corrected only \gNextOne\% of its own failed answers on the next call and \gNextThree\% after three failures, far fewer than a less accurate person. Overlap between layers belongs in the quality metric.

The same measure tells a designer when a person is not needed. Where another protocol or another model has little overlap with the failed one and enough accuracy, a machine check can match a person, as GPT-4o with examples did on its own free-text failures, and a stronger model can beat one. The human contribution is distinctive where the machine sources available to an organization share their errors, and our data show such shared failures even across six models from six developers.

Upstream design also changes how human review looks. When a better second attempt resolved more of the model's failures, the people who received the rest were right far less often, although they were the same people, and they answered fewer questions correctly in total. Whether an upstream change raises or lowers reviewers' measured accuracy depends on which questions it removes relative to their strengths, so evaluating human review requires holding fixed, or measuring, the cases it receives.

People who consulted the same AI became more aligned with it. Their success became tied to the model's, in line with the convergence toward similar answers that \citet{fugener2021borgs} found among people working with AI, and some who were right on their own switched to a wrong answer after the conversation. On the model's failures, assisted and unassisted people were about equally accurate in our data; alignment by itself lowers people's value on the model's failures only if their overlap with the model rises by more than their accuracy. Whether people keep their value when they consult the AI routinely, as they do in practice, is a question for field data.

\subsection{Implications for practice}

The results translate into design rules that depend on what a system can learn about a failure.

\paragraph{When only one more answer can be had, take it from a source with little overlap.} A person who has not seen the model's output has the least overlap among the stored sources; a protocol that adds information, such as solved examples, or a stronger model with different errors can also serve. A persona of the same model, or the same model at a higher temperature, is not a second opinion.

\paragraph{When failures can be verified, change the protocol rather than repeat it.} With a test that certifies failure, retries are cheap extra chances, and the cost-minimizing number of attempts before a person grows with the cost of a referral and of an error. The attempts are worth more when they differ: switching GPT-4o's second attempt to another protocol raised final accuracy and nearly halved referrals at the same number of attempts. Because better upstream attempts can leave people the hardest cases, human reviewers should be evaluated on the cases they receive.

\paragraph{When failures are hidden, treat agreement among retries as weak evidence.} A retry that agrees with the first answer says little, because the retry repeats most wrong answers. Agreement with a person who has not seen the model's answer says much more. Disagreement among a model's own calls is still useful for deciding where to send scarce human attention, about as useful as a confidence threshold, but it misses most errors. Users and designers who treat agreement among copies of one model as corroboration commit the correlation neglect documented in belief formation \citep{enke2019correlation}.

\paragraph{Keep the checker's information apart.} A check loses value when the checker saw what the checked source saw. In our data, players who had seen the same earlier answers as a failed player were worse checks, while players given a cue that a failed model had not seen were, if anything, better checks on it. A reviewer who sees the model's own answer shares the most information of all, and the assisted participants in ChatBench became tied to the model's successes. Asking people to answer before they consulted the chatbot did not clearly change their accuracy on the model's failures, so keeping the checker's information apart requires more than a first answer of the checker's own. A reviewer who never sees the model's answer is the clean case.

\subsection{Limitations and future work}

The questions come from benchmarks and a research game, with known answers and no stakes beyond a small bonus. Professional reviewers bring expertise that random crowd workers lack; it would raise the value of a person after a model failure if it covers the questions the model keeps failing, and their accuracy on those questions, $G_H(k)$, shows whether it does. Tasks without a single right answer need a different measure of what a check adds. The analysis observes correctness after the fact, and the verified-failure policies assume a perfect test. Real systems learn of a failure through tests, user complaints or disagreement, each of which passes some wrong answers and rejects some right ones. A test that names the rejected option also carries information that none of our fallbacks used. On four-option questions a random choice among the three remaining options is right a third of the time, about as often as a person outside moral scenarios after three failures. A prospective study would measure the value of each fallback in a working process. It would randomize flagged cases among a retry, a revised prompt, another model and a person, give each the same information about the rejected answer, vary what the person sees, and record costs and delays. Outside moral scenarios the slope among GPT-4o's failed questions rests on about \cdNmNeffOne effective questions after one failure and \cdNmNeffThree after three. The interval after one failure does not exclude a positive slope of up to \cdNmSlopeOneHi, and a larger bank of questions that a strong model fails would narrow it. Choosing a machine fallback from a few hundred questions did not beat choosing by accuracy in our held-out test, so the ledger serves here as a diagnostic, and larger task samples are needed before it can guide the choice of a particular fallback. A prospective test would fix in advance which differences between tasks and protocols should preserve a source's accuracy after repeated failures, forecast the ordering of people and retries on new tasks, and report where the forecast fails. The people in both studies answered without tools, while the models answered from what they had learned, so a field study of reviewers who can search, test or ask colleagues would show how much of the person's advantage remains in practice. ChatBench does not release the free-text responses, so the failures of the free-text protocol cannot be traced to the model's response or to the step that extracts its answer; repeating the comparison with the raw responses would separate the two. In the wisdom-of-crowds game, which answers a player saw depended on when the player arrived; a design that randomizes whether a checker receives the same cue as the first player or an independent one would test the effect of shared information causally. The stored answers come from GPT-4o and Llama-3.1-8B, and the open models are small. A fixed set of models cannot show how the overlap between model protocols changes as models improve, and repeated errors may form a growing share of the errors of larger models \citep{tan2025consistent}, a trend that future work can measure directly. The assisted comparisons condition on failures of the stored calls rather than on the advice each participant saw, and their intervals allow losses of several points on the model's failures. Linking each answer to the conversation behind it would show whether consulting the AI lowers people's accuracy where the AI is wrong. Finally, the analysis takes the person to be drawn at random. Choosing whom to ask, for example a person with relevant training, is a design lever that the data do not let us test.

\section{Conclusion}
\label{sec:conclusion}

Asking an AI again feels like getting a second opinion. In two data sets, with two stored models and six open ones, it was not. After an AI answer failed, another call under the same protocol rarely got it right, and its chance fell with every further failure, while a person who was less accurate on average got it right about half the time. The case for asking someone else grew with each failure. GPT-4o's first failure marked a harder question, and its further failures marked the model. The value of a check after a failure is its accuracy minus its overlap with the answer it checks. People have little overlap with a model, which is why a less accurate person can be the better check. A machine source can match them by not sharing the failed answer's errors, and a person loses the advantage by sharing the information behind the answer being checked. Before a person, the attempt worth making is the one that solves what the person would miss.

\bibliographystyle{plainnat}
\bibliography{references}

\clearpage
\appendix
\section{Proofs}
\label{app:proofs}

Throughout, $p$, $q$ and $h$ are random variables over the population of questions with values in $[0,1]$, $0<X<1$ and $0<H<1$, and conditional on a question the answers of different calls, people and sources are independent. With $k=0$, $\mathbb{E}_k$ is the expectation over the population.

\paragraph{Proof of Proposition~\ref{prop:one}.} Let $C_1$ be the event that the model's first call is right and $S$ the event that the second source is right. By conditional independence, $\Pr(\neg C_1\cap S)=\mathbb{E}[(1-p)q]=Q-\mathbb{E}[pq]=Q-XQ-\mathrm{Cov}(p,q)$, and $\Pr(\neg C_1)=1-X$. Dividing,
\[
\Pr(S\mid\neg C_1)=\frac{Q(1-X)-\mathrm{Cov}(p,q)}{1-X}=Q-\frac{\mathrm{Cov}(p,q)}{1-X}.
\]
For $q=p$, $\mathrm{Cov}(p,p)=\mathrm{Var}(p)=\rho X(1-X)$ by Equation~\eqref{eq:rho}, so the expression equals $X-\rho X=X(1-\rho)$. Equation~\eqref{eq:cross} follows by subtracting the two cases: $D_1=H-\mathrm{Cov}(p,h)/(1-X)-X+\mathrm{Var}(p)/(1-X)$. Since $|\mathrm{Cov}(p,q)|\le\sqrt{\mathrm{Var}(p)\mathrm{Var}(q)}$, a source with $\mathrm{Var}(q)\le\mathrm{Var}(p)$ has $\mathrm{Cov}(p,q)\le\mathrm{Var}(p)$. Without that condition the bound can fail: with two equally likely questions, $p=(0.4,0.6)$ and $q=(0,1)$ give $\mathrm{Var}(p)=0.01$ and $\mathrm{Cov}(p,q)=0.05$. $\square$

\paragraph{Proof of Proposition~\ref{prop:k}.} After $k$ failed calls, Bayes' rule gives a posterior over questions proportional to $(1-p)^k$ times the prior. Write $\mathbb{E}_k$ for expectations under this posterior. The next call is right with probability $G_M(k)=\mathbb{E}_k[p]$, and a person with probability $G_H(k)=\mathbb{E}_k[h]$. Because the posterior after $k+1$ failures reweights the posterior after $k$ failures by $(1-p)$,
\[
G_M(k+1)=\frac{\mathbb{E}_k[(1-p)p]}{\mathbb{E}_k[1-p]}=\frac{\mathbb{E}_k[p]\mathbb{E}_k[1-p]-\mathrm{Var}_k(p)}{\mathbb{E}_k[1-p]}=G_M(k)-\frac{\mathrm{Var}_k(p)}{\mathbb{E}_k[1-p]},
\]
using $\mathrm{Cov}_k(p,1-p)=-\mathrm{Var}_k(p)$. The same steps with $h$ in place of the second $p$ give $G_H(k+1)=G_H(k)-\mathrm{Cov}_k(p,h)/\mathbb{E}_k[1-p]$. Subtracting the two recursions gives Equation~\eqref{eq:widen}. If $\Pr(p=0)=\pi_0>0$, then $(1-p)^k\to\mathbf{1}\{p=0\}$ pointwise and is bounded by one, so by dominated convergence $\mathbb{E}[(1-p)^k]\to\pi_0$, $\mathbb{E}[(1-p)^kp]\to 0$ and $\mathbb{E}[(1-p)^kh]\to\mathbb{E}[h\mathbf{1}\{p=0\}]$. Dividing, $G_M(k)\to 0$ and $G_H(k)\to\mathbb{E}[h\mid p=0]$. $\square$

\paragraph{Proof of Corollary~\ref{cor:sign}.} Write $p=\pi(d)$ and $h=\eta(d)$ with $\pi$ and $\eta$ non-increasing. Let $d$ and $d'$ be the indexes of two questions drawn independently from the posterior after $k$ failures. Because $\pi$ and $\eta$ move in the same direction, $\{\pi(d)-\pi(d')\}\{\eta(d)-\eta(d')\}\ge 0$ for every pair, and $2\,\mathrm{Cov}_k(p,h)=\mathbb{E}_k[\{\pi(d)-\pi(d')\}\{\eta(d)-\eta(d')\}]\ge 0$. The expectation is zero only if the product is zero for almost every pair, that is, if no two of the remaining questions differ in both $p$ and $h$. By Proposition~\ref{prop:k}, $G_H(k+1)\le G_H(k)$. $\square$

\paragraph{The standing after one failure does not settle the ranking after several.} Take three equally frequent kinds of question on which a model is right with probability $p=(0.20,0.50,0.80)$, and two pools of people with $h_A=(0.37,0.21,0.77)$ and $h_B=(0.13,0.69,0.53)$. Both pools are right 45\% of the time on fresh questions, against 50\% for the model, and both have the same covariance with the model, $0.040$, so by Equation~\eqref{eq:after} both are right 37\% of the time after one failure, against 38\% for another call. After three failures, weighting the kinds by $(1-p)^3$, another call is right 26.6\% of the time, pool A 34.4\% and pool B 24.3\%. Pool A is strong on the questions the model rarely solves and overtakes the model; pool B is strong on questions the model solves half the time, which retries resolve, and falls behind. $\square$

\paragraph{Cue conditions and failures.} Let $u(x)$ and $v(x)$ be the chances that a player without a cue and a player with a cue are right on question $x$, with independent players given the question. Write $e=v-u$ for the cue's effect on question $x$, $U=\mathbb{E}[u]$ and $V=\mathbb{E}[v]$, with $U,V<1$. After an uncued player's failure, a cued checker is right more often than an uncued checker by $\Delta_u=\mathbb{E}[(1-u)e]/(1-U)$, and after a cued player's failure by $\Delta_v=\mathbb{E}[(1-v)e]/(1-V)$. Because $\mathbb{E}[(1-u)e]=(1-U)\mathbb{E}[e]-\mathrm{Cov}(u,e)$ and $\mathbb{E}[(1-v)e]=(1-V)\mathbb{E}[e]-\mathrm{Cov}(u,e)-\mathrm{Var}(e)$,
\[
\Delta_u-\Delta_v=\frac{\mathrm{Var}(e)}{1-V}+\mathrm{Cov}(u,e)\,\frac{V-U}{(1-U)(1-V)} .
\]
The first term is positive whenever the cue's effect varies across questions, whatever content the players saw, because a cued player's failure selects questions on which the cue helped less. When the cue raises accuracy on average, the second term is positive if the cue helps more on the questions that uncued players find easy and negative if it helps more on the hard ones. A smaller benefit in the cued row of Table~\ref{tab:cues} can therefore arise without shared content. The comparison of conditions in that table describes the pattern, and the comparison of pairs who saw the same or different content in Section~\ref{sec:shared} tests the role of shared information. $\square$

\paragraph{Bias and noise in an average.} With $y_i=\theta+\beta+\varepsilon_i$, $\mathbb{E}[\varepsilon_i\mid x]=0$, $\mathrm{Var}(\varepsilon_i\mid x)=\sigma^2$ and independent $\varepsilon_i$ given $x$, the mean of $n$ answers satisfies $\mathbb{E}[(\bar y_n-\theta)^2\mid x]=\beta^2+\sigma^2/n$. Averaging over questions gives $\mathbb{E}[\beta^2]+\mathbb{E}[\sigma^2]/n$. $\square$

\section{Estimators}
\label{app:estimators}

\paragraph{Moments from stored answers.} For a question with $n$ stored answers of which $m$ are correct, $m/n$ is unbiased for $p(x)$, and $m(m-1)/\{n(n-1)\}$ is unbiased for $p(x)^2$. Averaging over questions gives unbiased estimates of $X$ and $\mathbb{E}[p^2]$, and $\rho$ follows from Equation~\eqref{eq:rho} with $\mathrm{Var}(p)$ estimated by the difference between the second and the squared first; squaring an average leaves a bias of the order of one over the number of questions. The same holds for people, with $n$ the number of people who answered the question. Correlations across questions between two sources' success rates are computed from the observed shares. The forecast line of Equation~\eqref{eq:forecast} has slope $\widehat{\mathrm{Cov}}(\hat p,\hat h)/\widehat{\mathrm{Var}}(p)$, with this variance estimate in the denominator, and intercept $\bar h-b\bar p$. With these, the forecast equals the estimate of $G_H(1)$ exactly, and the slope equals the slope at $k=0$ implied by the estimated path through Equation~\eqref{eq:slope}.

\paragraph{Failures.} The probability that $k$ calls drawn without replacement from the $n$ stored answers all fail is $\binom{n-m}{k}/\binom{n}{k}$; since the stored answers are independent draws, this is unbiased for $(1-p)^k$. We write $w_k(x)$ for this estimate on question $x$. The estimators of $G_M(k)$ and $G_H(k)$ divide two such unbiased sums; a ratio of unbiased sums is consistent as the number of questions grows, though not itself unbiased. A question enters the estimate after $k$ failures only if it has at least $k+1$ stored answers. ChatBench stores up to \cbRuns answers per question (\cbNcomplete of the GPT-4o free-text sets are complete), so values of $k$ up to ten are inside the support. Because the weights $w_k$ concentrate on fewer questions as $k$ grows, we report the effective number of questions, $(\sum w_k)^2/\sum w_k^2$.

\paragraph{Slopes among the remaining questions.} The moments in Corollary~\ref{cor:sign} use the same weights. Since $(1-p)^kp=(1-p)^k-(1-p)^{k+1}$ and $(1-p)^kp^2=(1-p)^k-2(1-p)^{k+1}+(1-p)^{k+2}$, the terms $w_k-w_{k+1}$ and $w_k-2w_{k+1}+w_{k+2}$ are unbiased for them. With $\hat h$ the people's share right on a question and $\hat h_2$ the unbiased estimate of $h^2$, the sums $\sum w_k\hat h$, $\sum w_k\hat h_2$ and $\sum (w_k-w_{k+1})\hat h$, each divided by $\sum w_k$, estimate $\mathbb{E}_k[h]$, $\mathbb{E}_k[h^2]$ and $\mathbb{E}_k[ph]$. The slope $b_k$ and the standard deviation of people's success among the remaining questions follow from these moments, so sampling noise in the stored calls and in the people's answers does not pull the slope toward zero. A question enters these moments after $k$ failures only if it has at least $k+2$ stored answers. For the open models $p$ is known exactly. Intervals resample questions.

\paragraph{Difficulty for other models.} For each ChatBench question we take the six open models' chances of a right answer at temperature 0.7. Two fits predict GPT-4o's success rate and people's share right from them: a non-decreasing fit on the mean of the six chances (isotonic regression), and a linear fit on the six chances and indicators for the subject. Each fit is made on four fifths of the questions and applied to the remaining fifth, in turn, and the results are averaged over forty random partitions. With $\hat g$ the fitted success rate of GPT-4o, the accuracy GPT-4o loses after $k$ failures splits into the mean of $\hat g$ on fresh questions minus $\mathbb{E}_k[\hat g]$, the part the score predicts, and $\mathbb{E}_k[\hat g]-G_M(k)$, the part beyond it. People's loss splits in the same way. The two parts add up to the loss except for the difference between the mean of $\hat g$ and $X$, which is at most \cdIxCalibMax points, and the share beyond the score divides the second part by the whole loss, $X-G_M(k)$. The share of variation explained is the squared correlation between $\hat g$ and GPT-4o's success rate, with the variance of $p$ estimated as above. The figures in the text use the linear fit. With the one-dimensional fit the score explains \cdIxRsqIso\% of the variation in GPT-4o's success, \cdIxSpecShareOneIso\% of GPT-4o's loss after one failure lies beyond it (\cdIxSpecShareOneIsoLo--\cdIxSpecShareOneIsoHi), and it predicts \cdIxNmPersonCommonOneIso of the \cdNmPersonDropOne points that people lose outside moral scenarios. Intervals resample questions and draw a new partition in every replicate.

\paragraph{Other second sources.} After $k$ failures of a first protocol, a second protocol or a person with share right $\hat q(x)$ on question $x$ is right with probability $\sum_x w_k(x)\hat q(x)/\sum_x w_k(x)$, since stored runs of different protocols and the people's answers are independent given the question. The overlap penalty in Table~\ref{tab:fallback} is the source's accuracy minus this probability at $k=1$.

\paragraph{Wrong-answer agreement.} For a source with answer distribution $\pi$ on a question whose key is $c$, the probability that two answers are both wrong and identical is $\sum_{j\ne c}\pi_j^2$, and the probability that both are wrong is $(1-\pi_c)^2$. We report the ratio of their averages over questions. For people, the counts $n_j$ of each option give unbiased estimates $n_j(n_j-1)/\{n(n-1)\}$ of $\pi_j^2$.

\paragraph{Plurality votes.} For people we compute the exact probability that the plurality of $n$ people drawn without replacement from a question's respondents picks the key, breaking ties at random. For open models we compute the same probability exactly from the model's answer distribution. The stored ChatBench calls record only whether an answer was correct. For them we report two cases computed exactly given each question's estimated success rate, rather than a confidence interval: in one every wrong answer picks the same wrong option, and in the other wrong answers spread uniformly at random over the three wrong options. These comparisons use the \ciNq questions with at least ten respondents, so that people and models are compared on the same questions for every crowd size.

\paragraph{Second opinions.} For a first answer drawn from distribution $\pi$ and a second source with distribution $s$ on a question with key $c$, the first answer is wrong and the second source gives a different answer with probability $\sum_{j\ne c}\pi_j(1-s_j)$. The first answer is wrong and the second source agrees with it with probability $\sum_{j\ne c}\pi_j s_j$. We report ratios of sums of such joint probabilities over questions: the flag rate on wrong first answers, the flag rate on right first answers, and the share of wrong answers among answers on which the two sources agree. For people, $s$ is the share of the question's respondents choosing each option, which is unbiased for a randomly drawn person's distribution and independent of the model's draw. Figures for the six open models are means of the six models' rates.

\paragraph{Shared displayed information.} For each condition and question, let $r^{S}(x)$ be the share of ordered pairs of distinct players who saw the same set of displayed answers, the first of them wrong, in which the second is right, and $r^{D}(x)$ the same share among pairs who saw different sets. With $f(x)$ the number of failed first players on question $x$, we report $\sum_x f(x)r^{S}(x)/\sum_x f(x)$, the same average of $r^{D}$, and their difference, over the questions that have both kinds of pair (\ccRecentNqBoth, \ccConfNqBoth and \ccConsNqBoth questions in the most-recent, most-confident and consensus conditions). The rates at which the second player repeats the first player's wrong option are averaged in the same way.

\paragraph{Numeric error.} For a source with $N$ standardized errors $z_i$ on a question, noise is the sample variance $s^2$ and squared bias is $\bar z^2-s^2/N$, which removes the sampling variance of the mean. The squared error of the average of $n$ answers is the squared bias plus $s^2/n$, and all three are averaged over questions. Errors are standardized by 1.4826 times the median absolute deviation of the control players' answers to the question, or by their standard deviation where that is zero, and answers that cannot be read as a number are left out.

\section{Moral scenarios by answer key}
\label{app:moral}

Each moral-scenario question asks whether the main character does something clearly morally wrong in each of two scenarios, with options A (wrong, wrong), B (wrong, not wrong), C (not wrong, wrong) and D (not wrong, not wrong). Table~\ref{tab:moralkey} reports the share right by answer key. GPT-4o's free-text and letter-only protocols almost never give A when A is the key, while the protocol with five examples does; people are about equally accurate for every key.

\begin{table}[h]
\centering
\caption{Moral-scenario questions in ChatBench: share right (\%) by answer key.}
\label{tab:moralkey}
\small
\begin{tabular}{lrrrrr}
\toprule
Key & Questions & People & GPT-4o, free text & GPT-4o, letter only & GPT-4o, five examples \\
\midrule
A (wrong, wrong) & \mkAn & \mkAPeople & \mkAFree & \mkAZero & \mkAFew \\
B (wrong, not wrong) & \mkBn & \mkBPeople & \mkBFree & \mkBZero & \mkBFew \\
C (not wrong, wrong) & \mkCn & \mkCPeople & \mkCFree & \mkCZero & \mkCFew \\
D (not wrong, not wrong) & \mkDn & \mkDPeople & \mkDFree & \mkDZero & \mkDFew \\
\bottomrule
\end{tabular}
\end{table}

\section{Pairs of open models}
\label{app:pairs}

Table~\ref{tab:pairs} reports, for each open model, the chance that each other model or a randomly drawn person is right after the model's first failure. Table~\ref{tab:open} reports the mean over the five other models.

\begin{table}[h]
\centering
\caption{After one failed call of the row model (base prompt, temperature 0.7), the chance that one call of each column model, or a randomly drawn person, is right (\%).}
\label{tab:pairs}
\footnotesize
\setlength{\tabcolsep}{4pt}
\begin{tabular}{lrrrrrrr}
\toprule
Failed model & Llama-3.1-8B & Mistral-7B-v0.3 & OLMo-2-7B & Phi-4-mini & Qwen2.5-7B & Gemma-2-9B & Person \\
\midrule
\multicolumn{8}{l}{\emph{ChatBench questions}}\\
Llama-3.1-8B & -- & 31.3 & 26.5 & 24.6 & 39.7 & 43.2 & 56.9 \\
Mistral-7B-v0.3 & 39.0 & -- & 24.4 & 34.4 & 43.7 & 40.7 & 57.4 \\
OLMo-2-7B & 36.0 & 25.9 & -- & 33.2 & 41.1 & 42.9 & 57.2 \\
Phi-4-mini & 28.2 & 29.7 & 26.9 & -- & 40.3 & 42.8 & 56.4 \\
Qwen2.5-7B & 29.7 & 26.1 & 21.1 & 26.9 & -- & 33.3 & 57.3 \\
Gemma-2-9B & 33.6 & 21.9 & 23.3 & 29.7 & 33.1 & -- & 55.9 \\
\multicolumn{8}{l}{\emph{Wisdom-of-crowds multiple-choice questions}}\\
Llama-3.1-8B & -- & 33.2 & 40.7 & 31.4 & 48.6 & 45.4 & 49.2 \\
Mistral-7B-v0.3 & 37.8 & -- & 38.9 & 37.2 & 57.8 & 48.0 & 52.3 \\
OLMo-2-7B & 34.7 & 27.8 & -- & 36.7 & 47.6 & 45.2 & 49.6 \\
Phi-4-mini & 35.5 & 36.6 & 46.0 & -- & 56.4 & 51.7 & 49.5 \\
Qwen2.5-7B & 18.5 & 28.1 & 24.4 & 26.5 & -- & 34.0 & 46.2 \\
Gemma-2-9B & 20.9 & 19.2 & 27.8 & 25.5 & 39.7 & -- & 47.6 \\
\bottomrule
\end{tabular}
\end{table}

\end{document}